\documentclass[reqno,11pt]{article}
\usepackage[margin=1in]{geometry}
\usepackage{amsmath,amsthm,amssymb,amscd,amstext,amsfonts}
\usepackage{mathtools}
\usepackage{mathrsfs}
\usepackage{thmtools}
\usepackage{booktabs,longtable,tikz}
\definecolor{navy}{HTML}{19354D}
\definecolor{sea}{HTML}{00685F}
\definecolor{pale}{HTML}{EDF7F4}
\definecolor{cloud}{HTML}{F0F4F8}
\definecolor{red}{HTML}{9B4429}
\tikzset{result/.style={rounded corners=2pt,fill=pale,draw=sea,thick,minimum height=26pt,minimum width=56pt,align=center},wire/.style={->,>=stealth,thick,draw=sea},tag/.style={font=\small,text=navy}}
\newcommand{\lab}[1]{\par\smallskip\noindent\textbf{#1}\enspace\ignorespaces}
\newcommand{\smal}[1]{\par\smallskip{\small #1\par}}
\newcommand{\tightlist}{\setlength{\itemsep}{1pt}\setlength{\parskip}{1pt}}
\newcommand{\sect}[1]{Appendix~\ref{#1}}
\newcommand{\finish}{\unskip\nobreak\hfill\(\square\)}
\usepackage{hyperref}
\usepackage{url}
\hypersetup{hidelinks,pdftitle={EFX exists for four agents along a cycle or at most ten goods}}
\newtheorem{theorem}{Theorem}
\newtheorem{corollary}{Corollary}
\newtheorem{lemma}{Lemma}
\newtheorem{proposition}{Proposition}
\theoremstyle{definition}
\newtheorem{definition}{Definition}
\theoremstyle{remark}

\newcommand{\F}{\mathcal F}
\newcommand{\Di}{\mathcal D}
\newcommand{\I}{\mathcal I}
\newcommand{\vac}[1]{\boxed{#1}}
\newcommand{\lead}[1]{\par\smallskip\noindent\textbf{#1}\enspace\ignorespaces}

\newcommand{\closer}{\unskip\nobreak\hfill\(\square\)}
\newcommand{\done}{\closer}
\allowdisplaybreaks[1]

\AtBeginDocument{%
  \setlength{\abovedisplayskip}{9pt plus 2pt minus 3pt}%
  \setlength{\belowdisplayskip}{9pt plus 2pt minus 3pt}%
}
\begin{document}

\title{EFX exists for four agents along a cycle or at most ten goods}
\author{Yaqiao Li\footnote{Shenzhen University of Advanced Technology, Shenzhen, China, liyaqiao@suat-sz.edu.cn}}
\date{}
\maketitle

\begin{abstract}
Whether an EFX allocation always exists for four additive agents
dividing indivisible goods is a major open problem in fair division. We
prove two existence results for complete allocations. First, if the four
agents sit around a round table and EFX is required only between
neighbors, we prove an EFX allocation always exists. In fact, our result
is stronger. Second, we give a partially computer-assisted proof that
an EFX allocation exists when there are at most ten goods.
\end{abstract}

\section{Introduction}

Envy-freeness asks that each agent value her own share at least as
much as anyone else's. Even a single indivisible good valued by two
agents can make this impossible. \emph{Envy-freeness up to any good}
(EFX) requires that any envy disappear upon the hypothetical removal
of \emph{any} one good from the envied bundle~\cite{nash,three}.
For additive valuations, this bounds the amount of envy by the value
the envying agent assigns to the least valuable good in that bundle.
Whether one can always meet this guarantee while allocating every good
is a central question in discrete fair division. Chaudhury, Garg and
Mehlhorn~\cite{three} settled it for three additive agents. The first
open case is four.

We prove two results for four agents by restricting different aspects
of the problem. First, we allow any number of goods and require EFX
between neighbors on a cycle fixed in advance. Second, we require EFX
between every pair and allow at most ten goods.

Formally, let $M$ be a finite set of goods and let $v_i:2^M\to
\mathbb R_{\ge 0}$ be monotone for each agent $i$.
An allocation is a family of pairwise disjoint bundles $X_i\subseteq M$, possibly empty.
It is \emph{complete} if their union is $M$. The directed EFX comparison
from $i$ to $j$ means
\begin{equation}\label{eq:efx}
 v_i(X_i)\ \ge\ v_i(X_j\setminus\{g\})\qquad\text{for every }g\in X_j.
\end{equation}
This includes goods of value zero to $i$. We count \eqref{eq:efx} as
one comparison, regardless of the size of $X_j$. For a graph $G$ on
the agents, $G$-EFX requires both directions of every edge. Ordinary EFX
uses the complete graph. A valuation is additive if
$v_i(B)=\sum_{g\in B}v_i(\{g\})$.

\begin{theorem}[Prescribed cycle]\label{thm:main}
For any prescribed cycle on four agents with nonnegative additive
valuations, there is a complete $C_4$-EFX allocation. The same allocation
can be chosen to satisfy at least eleven of the twelve directed EFX
comparisons. Furthermore, the conclusion holds when three valuations
are additive and the fourth is any monotone valuation.
\end{theorem}

Thus any possible failure lies on a diagonal of the prescribed cycle.
The proof of Theorem~\ref{thm:main} uses no computer search.

\lead{A sufficient condition for full EFX.}
Write the cycle as $a,c,b,d,a$ and call $c$ the \emph{chooser}.
Deleting $c$ leaves a path with \emph{center} $d$ and \emph{leaves} $a,b$.
The three \emph{offering agents} $a,b,d$ make an \emph{offer} $S$ if
they can assign themselves disjoint bundles outside $S$ so that they
are mutually EFX and each satisfies EFX toward $S$. Such an assignment
is an \emph{offer witness}, or \emph{witness}. It is \emph{complete}
if it assigns every good outside $S$.

Our proof gives a stronger conclusion under the genericity assumption
of Section~\ref{sec:offers}. If the chooser's inclusion-maximal favorite
offer $S$ admits a complete witness, then $c$ can keep $S$ in a complete
$K_4$-EFX allocation (Theorem~\ref{thm:complete}). The other three
bundles may change. For four additive agents, a complete witness for
even \emph{one} chooser's favorite offer suffices. Thus, after the
genericity reduction, it remains to establish full $K_4$-EFX only
when \emph{every witness for every chooser's favorite offer is
incomplete}.

\lead{The chooser need only pick a favorite offer.}
A surprising feature of Theorem~\ref{thm:main} is that $c$ can
simply pick an inclusion-maximal favorite offer $S$ and leave the rest of
the division to $a,b,d$. \emph{They need only know which bundle she
chose.} Using the genericity reduction of Section~\ref{sec:offers}
on their valuations alone, they can fix a division for each
inclusion-maximal offer in advance. Deleting any good from any of
their three bundles leaves another offer, so $c$'s choice certifies
all three of her EFX comparisons.

Our second result guarantees all twelve comparisons for a bounded number of goods.

\begin{theorem}[At most ten goods]\label{thm:ten}
For four agents with nonnegative additive valuations and at most ten
goods, a complete $K_4$-EFX allocation exists.
\end{theorem}

For Theorem~\ref{thm:ten} we consider each additive agent in turn as
chooser. The proof ends with a finite check of systems of linear
inequalities and disjunctions over real item values.

\subsection{Related work}

\lead{Complete EFX for goods.}
Caragiannis et al.~\cite{nash} introduced EFX. Plaut and
Roughgarden~\cite{plaut} obtained existence for identical valuations
and for two agents. Building on the three-agent result~\cite{three},
Akrami et al.~\cite{simple} gave a proof that allows two arbitrary monotone
valuations when the third satisfies their maximin-share feasibility
condition. Mahara~\cite{mahara} treated two valuation types, and
Prakash HV et al.~\cite{types} established existence for three additive
types with arbitrary multiplicities. In particular, four additive
agents with a repeated valuation admit complete $K_4$-EFX.
The weighted-coverage counterexamples of Akrami et al.~\cite{negative}
show why one cannot freely drop the valuation restrictions for complete
graphs. They leave the additive question open.

\lead{Partial allocation and approximation for four agents.}
Berger et al.~\cite{almost} proved that four additive agents can
satisfy EFX on all pairs while leaving at most one good unallocated.
For complete allocations, the result of Amanatidis, Filos-Ratsikas
and Sgouritsa~\cite{approx} for up to seven additive agents gives
$\tfrac23$-EFX. Each agent values her own bundle at least two thirds
as much as any other bundle after any one good is removed from it.
Ashuri, Gkatzelis and Sgouritsa~\cite{two} proved complete EF2X for
four agents in a class including additive valuations. Here envy must
disappear after the removal of any two goods from the envied bundle.
Theorem~\ref{thm:main} allocates every good and retains the exact
one-good comparison in at least eleven directions.

\lead{Prescribed comparisons.}
Payan, Sengupta and Viswanathan~\cite[full version, Theorem 4.2 and
Proposition 4.7]{graph} studied EFX on an agent comparison graph.
Their results include the four-vertex path
for general valuations and, by their identical-core theorem, the
four-cycle when one pair of opposite agents has identical valuations.
The cycle adds the constraint between the two endpoints of the path.
Anholcer et al. studied a different quantifier order for
Borda valuations. For the cycle they obtain universal picking sequences
at twelve, thirteen and fourteen goods, and prove impossibility at
eleven goods~\cite[Propositions 6.5 and 6.6]{draft}.
A single picking sequence must work across preference profiles there.
Our division can depend on the profile and the number of goods is unrestricted.

\lead{Complete allocation for bounded number of goods.}
Mahara's $n+3$ bound~\cite{mahara} gives
seven goods at $n=4$. Cui, Wang and Wei~\cite{threshold} give eight
for monotone valuations. Alkassar, Fouz and Mehlhorn~\cite{nine}
give a computer-assisted proof for four additive agents and at most
nine goods. With three types of goods, Atashbar~\cite{fifteen}
reports certificates through fifteen goods for four agents.
Theorem~\ref{thm:ten} extends the four-agent additive bound
to ten goods without restrictions on types.

\lead{The offer argument.}
The closest precedent for our proof is the feasible-set argument of
Alkassar et al.~\cite[Section 3.2, Lemma 4]{compatible} for three agents.
For two compatible valuations they complete a maximal feasible set so
that the deletions from both remaining bundles are feasible. A third
agent can take a favorite feasible set. We use the same final implication.
A related menu formulation appears in a Prove2Me project led by
Fakhry~\cite{menu}. Its formalization target concerns at most ten goods,
a monotone chooser and three additive agents, two of them bivalued.

\section{Offers, witnesses and certificates}\label{sec:offers}
We use the standard genericity reduction for additive valuations
\cite[Lemma 1, arXiv version]{three}. For existence it suffices to work
with distinct subset sums for the three offering agents, leaving the monotone
chooser unchanged. In particular, the offering agents value every good positively.
We assume $M\ne\varnothing$, as the empty instance is immediate.
The structural statements about a \emph{specified} offer below use
these standing assumptions. Theorems~\ref{thm:main} and~\ref{thm:ten}
allow ties and zero values.

Call $\I=\{a,b,d\}$ the \emph{offering agents}. Fix their additive valuations.
Write $i(B)=v_i(B)$ and $i(g)=v_i(g)=v_i(\{g\})$.
We use $AB$ for disjoint union and
$B\pm x$ for adding or deleting a good. Put
\[
 \Di(B)=\{B-x:x\in B\},\qquad
 \rho_i(B)=\max_{H\in\Di(B)}i(H),\qquad
 \rho_i^2(B)=\max_{H\in\Di(B)}\rho_i(H),
\]
with empty maxima zero. For additive $i$, a \emph{min-good deletion} of $B$
removes a good of least value to $i$. For nonempty $B$ the resulting
bundle has value $\rho_i(B)$, the \emph{EFX threshold} for $B$.
For $|B|\ge2$, the superscript in $\rho_i^2(B)$ denotes a second
deletion. This is the value left after removing the two least valuable
goods. Removing a good or replacing it by a cheaper one cannot
increase $\rho_i$, as one sees by matching the deletions.

\lead{Ordinary envy and X-envy.}
The prefix X marks an EFX comparison. For an agent $i$ holding $A$
and comparing it with $B$, we use the following terminology.
\[
\begin{array}{ll}
 i(A)\ge i(B) & i\text{ does not envy }B,\\
 i(A)\ge\rho_i(B) & i\text{ is X-content with respect to }B,\\
 i(A)<\rho_i(B) & i\text{ X-envies }B.
\end{array}
\]
In particular, an agent can envy a bundle and still be X-content
with respect to it. We say two agents are \emph{mutually EFX} if
neither X-envies the other's bundle.

\lead{Offers and non-offers.}
A bundle $S$ is an \emph{offer} if we can assign disjoint bundles
$X_i\subseteq M\setminus S$ to the offering agents so that they
are mutually EFX and none X-envies $S$. Such a triple is an
\emph{offer witness}, or simply a \emph{witness}. A good outside $S$
left unassigned is a \emph{spare}. The family $\F$ of offers depends
only on the three offering agents. It is closed under taking subsets
because a witness for $S$ works for every subset of $S$.

A set outside $\F$ is a \emph{non-offer}. A \emph{non-offer deletion}
of $A$ is a bundle $A-x$ with $x\in A$ and $A-x\notin\F$.
A \emph{minimal non-offer} $H$ is a non-offer all of whose proper
subsets are offers. By downward closure, it suffices to check
$\Di(H)\subseteq\F$ once $H\notin\F$ is known.
Every singleton is an offer via three empty bundles, so every
non-offer has at least two goods.

For the structural results fix an arbitrary inclusion-maximal offer
$S$. It is nonempty and every proper superset is a non-offer.

\begin{definition}[Cycle and complete-graph certificates]\label{def:cert}
A \emph{$C_4$-certificate} for $S$ is a partition $(A,B,D)$ of $M\setminus S$,
assigned to $a,b,d$ respectively, satisfying
\begin{align}
 a(A)&\ge\max\{\rho_a(D),\rho_a(S)\},&
 b(B)&\ge\max\{\rho_b(D),\rho_b(S)\},\nonumber\\
 d(D)&\ge\max\{\rho_d(A),\rho_d(B)\},&
 \Di(A)\cup\Di(B)&\subseteq\F.\label{eq:certificate}
\end{align}
It is a \emph{$K_4$-certificate} if it is also a witness for $S$ and
$\Di(D)\subseteq\F$.
\end{definition}
Each deletion may have its own witness, possibly leaving goods unused.
A $C_4$-certificate imposes no comparison between the leaves or from
$d$ toward $S$.

\lead{What a certificate gives.}
If $S$ is a favorite offer of $c$, a $C_4$-certificate suffices to
finish the allocation. Give $S$ to $c$ and use $(A,B,D)$ as assigned
in Definition~\ref{def:cert}. The three inequalities in
\eqref{eq:certificate} give six directions. For the remaining two,
\[
     L\in\{A,B\},\ x\in L
       \quad\Longrightarrow\quad L-x\in\F
       \quad\Longrightarrow\quad c(L-x)\le c(S).
\]
Thus a $C_4$-certificate gives a complete $C_4$-EFX allocation.
A $K_4$-certificate gives a complete $K_4$-EFX allocation.
The witness supplies the other three comparisons by the offering
agents, and $\Di(D)\subseteq\F$ supplies the comparison from $c$ to $d$.
A non-offer deletion alone does not imply X-envy by $c$. It only prevents us
from deducing the comparison from the optimality of $S$.

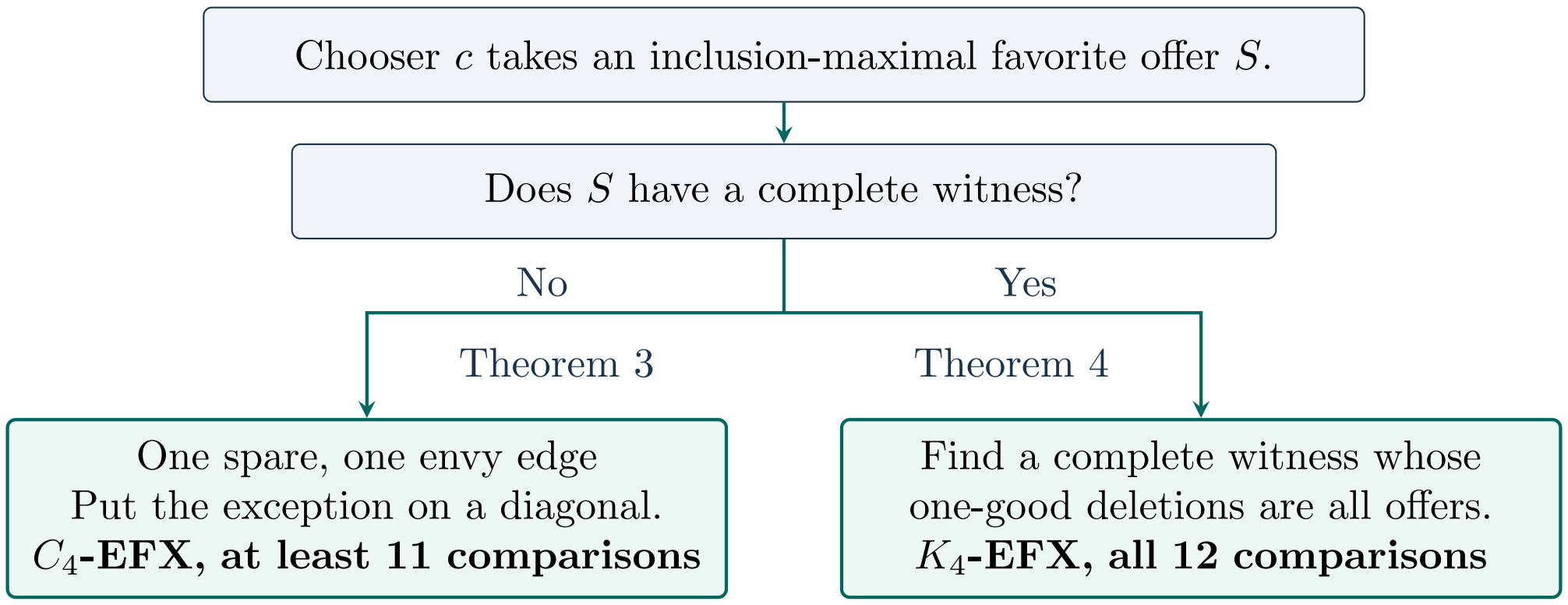
\begin{figure}[!htbp]
\centering
\begin{tikzpicture}[x=1cm,y=1cm,font=\small,
  stage/.style={draw=navy,rounded corners=2pt,fill=cloud,align=center,
    inner sep=5pt,minimum height=8mm},
  endnode/.style={result,text width=5.75cm,minimum height=14mm,inner sep=5pt}]
\node[stage,text width=9.5cm] (s) at (0,0)
  {Chooser $c$ takes an inclusion-maximal favorite offer $S$.};
\node[stage,text width=8.0cm] (test) at (0,-1.16)
  {Does $S$ have a complete witness?};
\draw[wire] (s)--(test);
\node[endnode] (i) at (-3.54,-3.85)
  {One spare, one envy edge\\Put the exception on a diagonal.\\\textbf{$C_4$-EFX, at least 11 comparisons}};
\node[endnode] (a) at (3.54,-3.85)
  {Find a complete witness whose\\one-good deletions are all offers.\\\textbf{$K_4$-EFX, all 12 comparisons}};
\draw[draw=sea,thick] (test.south)--(0,-2.19);
\draw[wire] (0,-2.19) -| node[pos=.29,above,tag]{No} (i.north);
\draw[wire] (0,-2.19) -| node[pos=.29,above,tag]{Yes} (a.north);
\node[tag] at (-1.93,-2.61) {Theorem~\ref{thm:incomplete}};
\node[tag] at (1.93,-2.61) {Theorem~\ref{thm:complete}};
\end{tikzpicture}
\caption{The chooser keeps $S$. Both branches use only the valuations
of $a,b,d$ to divide the remaining goods and certify every one-good deletion.}
\label{fig:cases}
\end{figure}

\subsection{Which witness to use}
A witness is \emph{complete} if it allocates all of $M\setminus S$.
One complete witness suffices for the right branch of
Figure~\ref{fig:cases}. Finding an incomplete witness does not settle
the question, since the same offer may also have a complete witness.

When no complete witness exists, choose a Pareto-maximal vector $p$
of capped utilities over the witnesses for $S$,
\[
              p_i=\min\{i(X_i),i(S)\} \qquad (i\in\I).
\]
No witness can increase a coordinate of $p$ without decreasing another.
Use $p_i$ as the \emph{utility floor} for agent $i$. Among the witnesses
meeting all three utility floors, that is, $i(X_i)\ge p_i$ for every $i$,
choose a Pareto-maximal vector of actual utilities. We call any witness
obtained by these two steps an \emph{extremal witness}. Every witness
meeting the utility floors has capped vector exactly $p$.

An extremal witness is Pareto maximal even among all EFX assignments
of the triangle on $M\setminus S$. A Pareto improvement would preserve
the comparisons with $S$ and all three utility floors. For ten goods we will
need this observation for \emph{every} Pareto-maximal capped vector
$p$ and every extremal witness with that vector.

\section{Diagrams of alternative assignments}\label{sec:diag}

\subsection{Minimal desired bundles and displacement}
The following observation explains why a trial assignment can improve
one agent's utility without creating X-envy in the other agents.
Give each agent $i$ under consideration a threshold $s_i$. Agent $i$
\emph{desires} $J$ if $i(J)>s_i$. A \emph{minimal desired bundle}
is inclusion-minimal among bundles desired by \emph{at least one}
of these agents. Thus
\[
  \exists i:\ i(J)>s_i,\qquad
  \forall k,\ \forall L\subsetneq J:\ k(L)\le s_k.
\]
In particular $\rho_k(J)\le s_k$ for every $k$. An agent $k$ already
receiving utility at least $s_k$ is X-content with respect to $J$.
We distinguish \emph{desiring} $J$ from \emph{reaching} a threshold,
which requires only $i(J)\ge s_i$. If $J$ is inclusion-minimal for
reaching at least one threshold, every proper subset lies strictly
below every threshold.

\begin{lemma}[Displacement]\label{lem:disp}
Consider four disjoint bundles. Assign some of them to distinct
offering agents. If each such agent is X-content with respect to all
four bundles, at least one of the initially unassigned bundles is an offer.
\end{lemma}
\begin{proof}
Until only one bundle is unassigned, let an unassigned offering agent
choose her favorite among the unassigned bundles and the one-good
deletions of assigned bundles. Taking a deletion displaces the former
owner and discards the removed good. The new owner is X-content
with respect to all four bundles by choice. The other owners remain
so because no rival bundle has grown. The number of unassigned bundles
decreases or, if unchanged, the number of assigned goods decreases.
The last unassigned bundle has never changed. The other three bundles
witness it.
\end{proof}

\begin{corollary}[At most one spare]\label{cor:spare}
Let $H,F$ be disjoint non-offers outside $S$. Suppose $u$ holds $P$
outside $HFS$, is X-content with respect to $H,F$, and prefers $P$
to $S$. At most one good lies outside $HFSP$. In particular, if
every owner in a witness prefers her bundle to $S$, at most one
of the three bundles has a non-offer deletion.
\end{corollary}
\begin{proof}
If there are two spares $x,y$, order them so $u(x)<u(y)$.
Give $P+y$ to $u$ and leave $H,F,S+x$ unassigned.
All three are non-offers, since $S$ is inclusion-maximal.
But $u(P+y)>u(S+x)$, so Lemma~\ref{lem:disp} gives a contradiction.
Non-offer deletions of two distinct witness bundles would supply
$H,F$, two spares and the third owner's bundle $P$.
\end{proof}

\subsection{Three trials for one offer}
Fix disjoint sets $H,Q$ with $Q$ a non-offer. Our aim is to witness
$H$. Write $i,j,k$ for the offering agents. Each column in the diagram
is a separate \emph{trial assignment}. In column $f_r$, agent $r$ is
unassigned. The boxed number $s_r$ is the utility required of the
bundle we will give her. Each plain entry is a bundle outside
$H\cup Q$.
\[
\renewcommand{\arraystretch}{1.55}
\begin{array}{c@{\qquad}ccc}
 \toprule
 &f_i&f_j&f_k\\ \midrule
 i &\vac{s_i} & P_j & P_k\\
 j & R_i &\vac{s_j}& R_k\\
 k & U_i & U_j &\vac{s_k}\\
 \bottomrule
\end{array}
\]
The two bundles in a column must be disjoint. Goods may be used again
in other columns. Check the following conditions.
\begin{enumerate}
\setlength{\itemsep}{2pt}
\item Each assigned agent $r$ receives utility at least $s_r$.
The two assigned agents are mutually EFX.
\item In column $f_r$, the number $s_r$ is at least agent $r$'s
EFX threshold for each of the two assigned bundles.
\item $s_r\ge\rho_r(H)$ for each agent $r$.
\end{enumerate}
For example, column $f_i$ assigns $R_i$ to $j$ and $U_i$ to $k$.
They are mutually EFX, $j(R_i)\ge s_j$, $k(U_i)\ge s_k$, and
$s_i\ge\max\{\rho_i(R_i),\rho_i(U_i),\rho_i(H)\}$. The two bundles
need not exhaust the goods outside $H\cup Q$.

\begin{lemma}[Three-trial offer lemma]\label{lem:vac}
If a diagram passes the three checks, then $H\in\F$.
\end{lemma}
\begin{proof}
If $r(Q)<s_r$ for each $r$, both assigned agents in any trial are
X-content with respect to $H,Q$ and each other's bundles.
Displacement gives the result since $Q$ is a non-offer.
Otherwise choose $J\subseteq Q$ inclusion-minimal for reaching at
least one threshold. Choose $r$ with $r(J)\ge s_r$ and give $J$ to
$r$ in column $f_r$. Agent $r$ is X-content with respect to the
other two bundles and $H$. By minimality, $k(J-z)<s_k$ for every
agent $k$ and every $z\in J$. Neither of the other agents X-envies $J$.
This witnesses $H$.
\end{proof}

When $Q$ reaches some threshold, we can also proceed as follows.
Start with $J=Q$ and use a column whose unassigned agent reaches
her threshold with $J$. Give her $J$. If $k$ X-envies $J$, some $J-z$ is worth more
to $k$ than her current holding and hence reaches $s_k$. Move to
column $f_k$, give $J-z$ to $k$, and use that column's assignments
for the other agents. Each such change removes a good, so the process
terminates. This explains the need for one column per agent.

\lead{Alternative owners of a bundle.}
For disjoint $H,V,P$, suppose $u$ holds $P$ and is X-content with
respect to $H,V$. We call $i,j$ \emph{alternative owners of $V$}
relative to $H$ with $u$ holding $P$ if each, given $V$, is
X-content with respect to $H,P$. This gives two trials.
\[
\begin{array}{c|cc}
\text{Agent}&f_i&f_j\\\hline
i&\text{unassigned}&V\\
j&V&\text{unassigned}\\
u&P&P
\end{array}
\]
Appendix~\ref{sharedold} constructs a third trial and uses
Lemma~\ref{lem:vac} to prove two bounds.

\subsection{A cut with two upper bounds}
The same two-budget EFX cut is used for an incomplete witness in
Appendix~\ref{s:cut} and for alternative owners in Appendix~\ref{move}.

\begin{lemma}[Two-budget EFX cut]\label{lem:cut}
Let $R$ be a set of goods. A set $B$ is within both budgets if
$i(B)\le b_i$ and $j(B)\le b_j$, where $b_i,b_j$ are nonnegative.
A third agent $u$ has a utility floor $p$. Assume there is no pair
$J,C$ satisfying all of the following.
\begin{equation}\label{eq:forbid}
\begin{gathered}
 J,C\subseteq R\text{ disjoint},\qquad
 J\text{ minimal for exceeding at least one budget},\\
 u(C)\ge\max\{p,\rho_u(J)\},\qquad \rho_k(C)\le b_k\quad(k=i,j).
\end{gathered}
\end{equation}
Suppose some partition of $R$ has one part within both budgets and
both parts worth at least $p$ to $u$. Then there is a partition with
both parts within both budgets, both worth at least $p$ to $u$, and
such that $u$ is X-content with either part relative to the other.
\end{lemma}
\begin{proof}
Maximize the lesser $u$-value over partitions with at least one part
$C$ within both budgets. Both parts reach $p$. If the other part
exceeds a budget, choose a minimal desired bundle $J$ there for the
thresholds $b_i,b_j$. By \eqref{eq:forbid}, $u(C)<\rho_u(J)$.
A min-good deletion of $J$ for $u$ lies within both budgets, and its
complement strictly contains $C$. This raises the minimum, a
contradiction. Thus both parts lie within both budgets. If $u$ would
X-envy the larger part from the smaller, moving a suitable good to
the smaller part raises the minimum while the reduced part stays
within both budgets.
\end{proof}

\section{When every witness is incomplete}\label{s:triangle}

Suppose that the inclusion-maximal offer $S$ has no complete witness. We will
use the structure of an extremal witness twice. It gives a $C_4$-certificate,
and it restricts any instance where complete EFX might fail.
The following lemma concerns only the three offering agents.

\begin{lemma}[Structure of an incomplete EFX assignment]\label{lem:triangle}
Consider a three-agent EFX assignment that is Pareto maximal among all
EFX assignments, allowing unassigned goods. If it is incomplete, then
there is exactly one spare $g$ and exactly one edge in the ordinary
envy graph. Denote the \emph{envier} by $e$, the \emph{envied agent}
by $t$, and the third agent, the \emph{bystander}, by $n$. Write
\[
  \begin{array}{c c c @{\qquad\qquad} c}
   e &\longrightarrow & t & n\\[-2pt]
   E && T & N
  \end{array}
  \qquad
  u_e=e(E),\quad u_t=t(T),\quad u_n=n(N).
\]
Here the arrow denotes ordinary envy, so $e(T)>u_e$ even though
$e(E)\ge\rho_e(T)$. All other comparisons of an owner with a rival's
full bundle go in the owner's favor. The following facts hold.
\begin{enumerate}
\setlength{\itemsep}{3pt}
\item There are $U\subsetneq E$ and $V\subsetneq N$ such that
$K=U+g$ and $F=V+g$ satisfy $\max\{\rho_i(K),\rho_i(F)\}\le u_i$ for all three agents $i$.
Only $n$ strictly prefers $K$ to her own bundle, and only $t$ strictly
prefers $F$ to hers. Moreover
\begin{equation}\label{eq:aux}
    t(K)>t(E),\qquad t(N)>\rho_t(T),\qquad e(K)>\rho_e(T).
\end{equation}
\item For all $h\in T$ and $i\in\{e,n,t\}$,
\begin{equation}\label{eq:replace}
                     i(T-h+g)\le u_i .
\end{equation}
\item For either prescribed $j\in\{e,t\}$ there is a partition $Y,Z$ of
$EN+g$ with
\begin{equation}\label{eq:cut}
\begin{aligned}
 n(Y)&\ge\max\{u_n,\rho_n(Z)\},&
 n(Z)&\ge\max\{u_n,\rho_n^2(Y)\},\\
 j(Z)&>\max\{j(Y),\rho_j(T)\},&
 \max\{k(Z),\rho_k(Y)\}&\le u_k\quad(k=e,t).
\end{aligned}
\end{equation}
Put $R=EN+g$. There is also a partition $P,Q$ of $R$ with both
parts within the budgets $u_e,u_t$, both worth at least $u_n$ to $n$,
and $n$ X-content with either relative to the other.
The same $P,Q$ work for both choices of $j$, with
\begin{equation}\label{eq:strongcut}
             j(Z)\ge\max\{j(N),j(K),j(P),j(Q)\}>j(R)/2 .
\end{equation}
\end{enumerate}
\end{lemma}

The proof is in Appendix~\ref{app:triangle}. We now use the absence
of a complete witness. This is the only extra hypothesis in the next
step.

\begin{lemma}[Endpoint cuts and offers]\label{lem:endpoint}
Let $j$ be either $e$ or $t$, and let $k$ be the other endpoint.
Use $Y,Z$ from \eqref{eq:cut} for $j$. Assign $T$ to $k$, $Y$ to $n$,
and $Z$ to $j$. The result is a complete EFX triangle outside $S$.
Agents $k,n$ remain X-content with respect to $S$,
whereas
\begin{equation}\label{eq:miss}
       p_j\ge\rho_j(S)>j(Z)\ge\max\{j(K),j(N),j(R)/2\}.
\end{equation}
Moreover $E,N,T,K,P,Q,Z$ are offers and
$\Di(Y)\cup\Di(T+g)\subseteq\F$.
\end{lemma}
\begin{proof}
The recipient of $T$ either keeps her original bundle or takes the one
she envied. By \eqref{eq:cut} her original utility suffices for EFX
toward $Y,Z$. Agent $n$ retains at least $u_n$ and is X-content
with respect to $T,Z$. Agent $j$ is X-content with respect to $T$
and prefers $Z$ to $Y$. Agents $k,n$ still meet their EFX thresholds
for $S$. If $j$ did too, this would be a complete witness.
The remaining bounds follow from the original comparisons with $S$
and \eqref{eq:strongcut}.

The following table lists separate witnesses. In the first five
rows take the bounds for $j=t$, so that $t(S)$ exceeds $t(N),t(K)$,
$t(E),t(P),t(Q)$ and $\rho_t(T)$. These bounds do not depend on which
endpoint was specified in the statement.
\[
\begin{array}{l@{\qquad}ccc}
\toprule
\text{Offer} & e& n& t\\ \midrule
 T,\ \ T-h+g\ (h\in T) & E&N&S\\
 E\text{ or }K &T&N&S\\
 N &T&K&S\\
 P &T&Q&S\\
 Q &T&P&S\\ \midrule
\text{Offer}& k& n& j\\ \midrule
 Z&T&Y&S\\
 Y-y\ (y\in Y)&T&Z&S\\
\bottomrule
\end{array}
\]
For the first row use \eqref{eq:replace} for $e,n$. For $t$,
$g$ is cheaper than every $h\in T$ by the same bound and genericity.
Thus $\rho_t(T-h+g)=t(T-h)\le\rho_t(T)$. In the next two rows $e$
improves by taking $T$, $n$ weakly improves with $N$ or $K$, and
$\rho_i(K)\le u_i$ for all three agents. For the rows offering $P,Q$,
use the EFX cut for $n$ and the fact that $e(P),e(Q)\le u_e$.

In the last two rows $j$ prefers $S$ to $Y,Z$ and $j(S)>\rho_j(T)$.
The first two owners meet their original utilities. In the last row
$n(Z)\ge\rho_n^2(Y)$ guarantees EFX toward every $Y-y$.
The remaining comparisons follow from \eqref{eq:cut}.
\end{proof}

\begin{theorem}[Incomplete witnesses]\label{thm:incomplete}
If $S$ has no complete witness, then $S$ has a $C_4$-certificate in which all
deletions of all three assigned bundles are offers. Among the nine
comparisons from the three owners toward one another and $S$, only
one may fail, and that comparison lies on a diagonal of the cycle.
\end{theorem}
\begin{proof}
Choose any extremal witness and use Lemmas~\ref{lem:triangle}
and~\ref{lem:endpoint}. The names $e,n,t$ permute $a,b,d$.

\lead{The center is an endpoint, $d\in\{e,t\}$.}
Take $j=d$ and let $k$ be the other endpoint. Give $T$ to $k$, $Y$ to $n$, and $Z$ to $d$.
The only failure is the comparison from $d$ to $S$, which lies on the diagonal $dc$.
All deletions are offers by the endpoint lemma and downward closure.

\lead{The center is the bystander, $d=n$.}
Let $e,n$ keep $E,N$ and give $T+g$ to $t$. All owners retain their
old comparisons to $S$, and $t$ improves. The center is X-content
with respect to $E$ and $T+g$ by
$n(T)<u_n$ and \eqref{eq:replace}. Agent $e$ X-envies $T+g$
because deleting $g$ leaves $T$, which $e$ prefers to $E$. This is
the only failure, and $et$ is the diagonal between the leaves.
The endpoint lemma again certifies every deletion.
\end{proof}

\section{When a complete witness exists}\label{sec:complete}
We impose no optimality condition on the witness. As throughout the
structural argument, $S$ is an inclusion-maximal offer.

\begin{theorem}[Complete witness]\label{thm:complete}
If $S$ has a complete witness, then it has a $K_4$-certificate.
\end{theorem}

We argue by contradiction. Throughout this section and
Appendix~\ref{app:sat}, the standing hypothesis for statements about
$S$ is that $S$ has no $K_4$-certificate. Under this hypothesis we
will prove that every proper subset of every holding in any witness
is an offer. One complete witness will then yield a contradiction.

\subsection{When two owners prefer their holdings to the offer}
\begin{lemma}[Extending a pair]\label{extend}
Suppose two agents hold disjoint bundles $A,B$ in a pool of goods
and are mutually EFX. They can divide the entire pool while remaining
mutually EFX, without either agent losing utility.
\end{lemma}
\begin{proof}
Write $i,j$ for the owners of $A,B$. If $i(A)\ge\rho_i(B+x)$ for
a spare $x$, give $x$ to $j$. If $j(B)\ge\rho_j(A+x)$, we can
instead give $x$ to $i$. If neither works, $i(B+x)>i(A)$ and
$j(A+x)>j(B)$. Have $i$ partition $AB+x$ to maximize the smaller
$i$-value. The partition $A,B+x$ guarantees that this minimum is at
least $i(A)$. Agent $i$ is X-content with either part relative to
the other, since otherwise moving a good would raise the minimum.
Let $j$ choose. She gets at least half her total, strictly more than
$j(B)$. Repeat for each spare.
\end{proof}

\begin{lemma}[Three-agent threshold lemma]\label{sat}
Assume $S$ has no $K_4$-certificate. Let $T$ be a minimal non-offer
disjoint from $S$. Suppose two
offering agents hold disjoint bundles outside $ST$, are mutually
EFX and do not X-envy $T$. Suppose each strictly prefers her
holding to $S$. If a good of $M\setminus ST$ remains unassigned, then
\[
                     k(S)<\rho_k(T)\qquad(k\in\I).
\]
\end{lemma}
We prove Lemma~\ref{sat} in Appendix~\ref{app:sat}, without using
Theorem~\ref{thm:complete} or any of the lemmas that follow.
The lemma turns a hypothesis about just two owners into a strict
inequality for \emph{all three} offering agents.

\begin{corollary}\label{satdel}
Suppose two offering agents hold disjoint bundles outside $SA$,
where $A$ is disjoint from $S$. If they are mutually EFX, neither
X-envies $A$, and each strictly prefers her holding to $S$, then
every proper subset of $A$ is an offer.
\end{corollary}
\begin{proof}
Otherwise take a minimal non-offer $T\subsetneq A$ and $x\in A\setminus T$.
For each owner $k$, the EFX comparison with $A$ guarantees utility at
least $\rho_k(T)+k(x)$. This exceeds $k(S+x)$ by Lemma~\ref{sat},
with $x$ as the spare. Displacement applied to the two holdings and
$T,S+x$ would make one of the latter two an offer, a contradiction.
\end{proof}

In particular, if all three owners of a complete witness prefer
their holdings to $S$, apply Corollary~\ref{satdel} to each holding
using the other two owners. Every deletion is an offer, so the
witness itself is a $K_4$-certificate. The same corollary will tell
us when to use the next argument.

\subsection{When an owner prefers the offer}\label{new}
Use $u,j,\ell$ for the three offering agents. If $u$ prefers $S$
to her bundle $U$, then in an auxiliary trial we can give $S$ to
$u$ while preserving her EFX comparisons.

\begin{lemma}[Two minimal non-offers]\label{dual}
Let $T,N$ be minimal non-offers, and suppose $S,T,N,U$ are disjoint.
Suppose $u$ holding $U$ is X-content with respect to $S,T,N$ and
$u(S)>u(U)$. Suppose also that giving $T$ to $j$ and $N$ to $\ell$
makes them mutually EFX, and that both prefer their respective
holdings to $S$. This configuration is impossible.
\end{lemma}
\begin{proof}
Put $G=M\setminus(STN)$, so $U\subseteq G$. Use the thresholds
\[
                     j(T),\qquad\ell(N),\qquad u(S)
\]
for $j,\ell,u$ respectively. If a proper subset of $G$ is desired,
take a minimal desired bundle $W$ inside it. If $j$ desires $W$, give
$W$ to $j$ and $S$ to $u$. They are mutually EFX by minimality and
neither X-envies $T,N$. Displacement contradicts the fact that
both are non-offers. The same argument applies to $\ell$. If $u$
desires $W$, giving $W$ to $u$ and $N$ to $\ell$ satisfies the
hypotheses of Lemma~\ref{sat} outside $ST$, with a spare in
$G\setminus W$. But $u(S)>u(U)\ge\rho_u(T)$.

Thus each threshold is at least the corresponding EFX threshold
for $G$. Assign $S$ to $u$ and $T$ to $j$. Displacement with $N,G$
shows that $G$ is an offer. Now give $G,T,N$ to $u,j,\ell$,
respectively. Agent $u$ retains at least $u(U)$, and neither of the other
agents X-envies $G$ or $S$. All deletions are offers, giving a
$K_4$-certificate.
\end{proof}

\begin{lemma}[Alternative owners when $u$ prefers $S$]\label{shared}
Let $T$ be a minimal non-offer. Suppose $S,T,U,V$ are disjoint.
Agent $u$ holding $U$ is X-content with respect to $S,T,V$ and
$u(S)>u(U)$. Suppose each of $j,\ell$, if given $V$, is X-content
with respect to $S,T,U$. This configuration is impossible, regardless
of how many goods lie outside the four bundles.
\end{lemma}
\begin{proof}
Choose a counterexample minimizing $|T|+|V|$. Define
\[
 t_k=\rho_k(T),\qquad q_k=\max\{t_k,\rho_k(V)\}\quad(k=j,\ell),
 \qquad Z=M\setminus(STV).
\]
Here $U\subseteq Z$. Both $k=j,\ell$ satisfy
\begin{equation}\label{small}
                  \max\{k(S),k(U)\}<q_k\le k(V).
\end{equation}
Indeed, if the left inequality fails, let $k$ choose between $S,U$.
Give the other bundle to $u$ and $V$ to the remaining agent.
The choice guarantees EFX for $k$ toward the other bundle and toward
$T,V$. Agent $u$ is X-content with either choice relative to all
remaining bundles. This witnesses $T$.

\lab{Step 1. The remaining goods form an offer.}
Every proper subset of $Z$ lies within the bounds $q_j,q_\ell,u(S)$
for the respective agents. Otherwise take a minimal desired bundle
$W\subsetneq Z$ for these thresholds. If $j$ desires $W$, giving
$W,V,S$ to $j,\ell,u$, respectively, witnesses $T$ by \eqref{small}
and minimality. The same applies to $\ell$. If $u$ desires $W$,
assign $W$ to $u$ and $V$ to $\ell$. Lemma~\ref{sat} applies
outside $ST$ with a spare, contradicting $u(S)>\rho_u(T)$.
Thus giving $S$ to $u$ and $V$ to $j$ allows displacement with
$T,Z$. It follows that $Z$ is an offer.

\lab{Step 2. Excluding an owner who can take $T$ without X-envying $V$.}
Suppose $j(T)\ge\rho_j(V)$, interchanging $j,\ell$ if necessary.
Then $j(T)\ge q_j$. Assign $T$ to $j$, $V$ to $\ell$ and $Z$ to $u$.
By Step 1 and $U\subseteq Z$ this gives a $K_4$-certificate unless
$V$ has a non-offer deletion. Inside that deletion choose a minimal
non-offer $N$. We have $j(T)>\max\{j(S),j(U)\}$ and
$j(T)\ge\rho_j(V)\ge j(N)$.

Consider $\ell$'s favorite among $S,U,T,N$. If it is $S$ or $U$,
give it to $\ell$, the other to $u$, and $T$ to $j$. This witnesses
$N$. If it is $N$, Lemma~\ref{dual} applies to $T,N,U$. If it is $T$,
both $j,\ell$ would be X-content with $T$ relative to $N,S,U$,
and $u$ holding $U$ would be X-content with respect to $N,S,T$.
Replacing $(T,V)$ by $(N,T)$ decreases the chosen size sum.
All alternatives are impossible.

\lab{Step 3. Both agents would X-envy $V$ if given $T$.}
For $k=j,\ell$ let $y_k$ be the least valuable good of $V$ to $k$
and let $V_k=V-y_k$ be her min-good deletion. Then
\[
 k(V_k)=\rho_k(V)>k(T),\qquad k(V_k)>\max\{k(S),k(U)\}.
\]
By minimality of $|T|+|V|$ with $T$ fixed, for either ordering $j,\ell$,
\[
 j(V_\ell)<\max\{t_j,\rho_j(S),\rho_j(U)\}.
\]
Indeed, otherwise we could replace $V$ by $V_\ell$ since $\ell$
can still take $V_\ell$ and $u(U)\ge\rho_u(V_\ell)$. We claim
\begin{equation}\label{cross}
                  \max\{j(S),j(U),j(y_\ell),j(V_\ell)\}<t_j .
\end{equation}
If the largest of the first three values reaches $t_j$, give $j$ the corresponding set. Its value exceeds $j(V_\ell)$ by the preceding display. Give $\ell$ the set $V_\ell$, and $u$ whichever of $S,U$ remains, choosing $S$ if both remain. This witnesses $T$. In particular $\ell$ cannot X-envy a singleton, and $u$ cannot X-envy a subset of $V$. The bound for $j(V_\ell)$ now follows too. This proves \eqref{cross} and implies $y_j\ne y_\ell$.

\lab{Step 4. Exchanging the least valuable goods.} Fix the order $j,\ell$ and put $B=Z+y_\ell$. We claim
\[
             \rho_j(B)\le t_j,\qquad
             \rho_\ell(B)\le\ell(V_\ell),\qquad
             \rho_u(B)\le u(S).
\]
Otherwise take a minimal desired bundle $W\subsetneq B$ for these
three thresholds. If $j$ or $u$ desires $W$, give $W$ to that agent
and $V_\ell$ to $\ell$. For $j$ use \eqref{cross} to see that $W$
is preferred to $S,V_\ell$ and $j(W)>t_j$. For $u$ use
$u(W)>u(S)>u(U)$. Minimality supplies the reverse EFX comparison.
A spare remains outside $ST$, so Lemma~\ref{sat} contradicts
$u(S)>\rho_u(T)$.

Only $\ell$ can desire $W$, so $j(W)\le t_j$. Assign $V_j$ to $j$.
If $y_\ell\notin W$, give $W$ to $\ell$, leaving $y_j$ unassigned.
Otherwise write $W=A+y_\ell$ with $A\subsetneq Z$ and give $\ell$
the set $A+y_j$. It is worth more than $W$ to $\ell$ and less than
$W$ to $j$ since their least valuable goods differ. A good of
$Z\setminus A$ remains unassigned. In both cases $j$ does not envy
the new holding and $\ell$ does not X-envy $V_j$ by \eqref{cross}
with the indices exchanged. Again Lemma~\ref{sat} gives a contradiction.

Now assign $S$ to $u$ and $V_\ell$ to $\ell$. Displacement with
$T,B$ makes $B$ an offer. Finally assign $T$ to $j$, $V_\ell$ to
$\ell$ and $B$ to $u$.
The three deletion bounds and \eqref{cross} give the required comparisons from $j,\ell$. Agent $u$ receives a superset of $U$. We have $\Di(T)\subseteq\F$ by hypothesis and $\Di(B)\subseteq\F$ because $B$ is an offer. To check $V_\ell$, suppose it has a non-offer deletion and choose a minimal non-offer $N$ therein. We have $j(T)>j(V_\ell)>j(N)$ and $j(T)>\max\{j(S),j(U)\}$ by \eqref{cross}. Repeat the four choices for $\ell$ in Step 2. A choice of $S$ or $U$ witnesses $N$, a choice of $N$ invokes Lemma~\ref{dual}, and a choice of $T$ reduces the size sum. Hence $\Di(V_\ell)\subseteq\F$ as well. The resulting $K_4$-certificate proves the lemma.
\end{proof}

\subsection{Assigning a minimal non-offer to the remaining agent}\label{completion}
\begin{lemma}[Completing the assignment]\label{fill}
Let $T$ be a minimal non-offer disjoint from $S$ and suppose
$k(S)>\rho_k(T)$ for at least one offering agent $k$.
Suppose two offering agents hold disjoint bundles outside $ST$, are
mutually EFX and do not X-envy $S$ or $T$. There is a complete
witness for $S$ in which the remaining agent receives $T$ and
strictly prefers it to $S$. Neither original owner need lose utility.
\end{lemma}
\begin{proof}
Apply Lemma~\ref{extend} on $M\setminus ST$. Let $U,V$ be the
resulting bundles of $u,v$, respectively, and call the remaining
agent $j$. Neither owner now X-envies $S$ or $T$. Put $t_j=\rho_j(T)$.

If $u(S)>u(U)$, then
\[
                       \max\{j(S),j(U),j(V)\}<t_j.
\]
Indeed if $j$'s favorite of the three reaches $t_j$ and is $S$ or $U$, give it to $j$ and the other to $u$, letting $v$ keep $V$. This witnesses $T$. If the favorite is $V$, then $j$ and $v$ can each take $V$, contradicting Lemma~\ref{shared}. Interchanging the pair handles $v(S)>v(V)$.

Otherwise both owners strictly prefer their holdings to $S$. Let $r=\max\{\rho_j(U),\rho_j(V)\}$. If $j(S)\ge\max\{t_j,r\}$, then giving $S$ to $j$ witnesses $T$ together with the pair. If $r>\max\{j(S),t_j\}$, give $j$ a deletion realizing $r$ and let the owner of the other holding keep it. These two agents are mutually EFX, prefer their holdings to $S$, and do not X-envy $T$. The deleted good is unassigned, contradicting Lemma~\ref{sat} since $k(S)>\rho_k(T)$. The values $t_j,j(S)$ are distinct from each other and from $r$ by disjointness, nondegeneracy and $|T|\ge2$. Thus $t_j>\max\{j(S),r\}$. In all cases we can give $T$ to $j$.
\end{proof}

\begin{proof}[Proof of Theorem~\ref{thm:complete}]
We claim that \emph{every proper subset of every holding of every
witness for $S$ is an offer}. Otherwise, choose a minimal non-offer
$T$ strictly contained in some holding $A$. The other two owners are
mutually EFX and neither X-envies $T$ or $S$. They cannot both
prefer their holdings to $S$ by Corollary~\ref{satdel}. Thus at least
one of them values $S$ above her holding and hence above her EFX
threshold for $T$.

Apply Lemma~\ref{fill}. We now have a complete witness assigning $T,U,V$ to $j,u,v$ respectively, with $j(T)>j(S)$. If both other owners also prefer their holdings to $S$, apply Corollary~\ref{satdel} to the two owners opposite each holding. All deletions are offers, giving a $K_4$-certificate.

Otherwise assume $u(S)>u(U)$. Giving $S$ to $u$ witnesses $U$ with
the other two holdings unchanged. Thus all deletions of $U$ and
also of $T$ are offers, the latter by minimality. As there is no
$K_4$-certificate, $V$ must have a non-offer deletion. Choose a
minimal non-offer $N$ inside it. Consider $v$'s favorite among $S,U,T,N$.
\begin{itemize}\tightlist
\item If it is $S$ or $U$, give that bundle to $v$, the other to
$u$, and $T$ to $j$. This witnesses $N$, since $j$ was already
X-content with respect to $S,U,V$ and $u$ weakly improves.
\item If it is $T$, then $v,j$ are alternative owners of $T$
relative to $N$ with $u$ holding $U$. Both are also X-content
with respect to $S$, contrary to Lemma~\ref{shared}.
\item If it is $N$, apply Lemma~\ref{dual}. In particular $j$ does
not X-envy $N$ since $N\subset V$.
\end{itemize}
This proves the claim. Applied to the given complete witness, it
makes every one-good deletion an offer. The witness is therefore a
$K_4$-certificate, a contradiction.
\end{proof}

\section{Proof of the cycle theorem}\label{sec:end}
\begin{proof}[Proof of Theorem~\ref{thm:main}]
Work under the standard reduction of Section~\ref{sec:offers} and
choose an inclusion-maximal favorite offer $S$ of $c$. The family is
finite and nonempty. Monotonicity implies that $S$ is inclusion-maximal
in $\F$. If $S$ admits a complete witness, Theorem~\ref{thm:complete}
gives a $K_4$-certificate. Otherwise Theorem~\ref{thm:incomplete}
gives a $C_4$-certificate with at most one failed comparison by the
offering agents, on a diagonal. In both cases all deletions of the
three assigned bundles are offers. Give $S$ to $c$.
For every other bundle $B$ and $x\in B$, membership $B-x\in\F$
implies $c(S)\ge c(B-x)$. This supplies all three remaining comparisons
and proves the theorem.
\end{proof}

\lead{The chooser's optimum.}
Under the genericity assumption of Section~\ref{sec:offers}, we have
\[
 \max_{X\ \mathrm{EFX}} v_c(X_c)
 =\max_{Q\in\F} v_c(Q)
 =\max_{\substack{X\ \mathrm{EFX}\\\text{at most one spare}}} v_c(X_c).
\]
The first maximum allows any number of unassigned goods. Every such
$X_c$ is an offer, witnessed by the other three holdings. Conversely,
take an inclusion-maximal favorite offer $S$. A complete witness
suffices by Theorem~\ref{thm:complete}. Otherwise the holdings $E,N,T$
of an extremal witness are themselves offers by Lemma~\ref{lem:endpoint}.
Giving $S$ to $c$ thus gives EFX with only $g$ unassigned.

In the latter case a complete allocation keeping $S$ must fail at least
one comparison, since otherwise the other holdings would witness $S$
completely. Each of $e\to c$, $t\to c$ and $e\to t$ can be the sole
failure. The first two follow by choosing $j=e,t$, respectively, in
Lemma~\ref{lem:endpoint}. For the third, give $g$ to $t$ as in the
last paragraph of the proof of Theorem~\ref{thm:incomplete}. The check
there uses only the roles $e,n,t$. The three underlying edges
form a triangle, exactly one of whose edges is a diagonal of any
prescribed four-cycle.

\begin{corollary}\label{cor:incident}
Fix a vertex $c$ and suppose the other three valuations are additive.
There is a complete allocation in which the only possible failure is
directed \emph{toward} $c$. In particular, $K_4-e$-EFX holds for some
edge $e$ incident to $c$.
\end{corollary}
\begin{proof}
Choose $S$ as above. If it has a complete witness, all twelve
comparisons can hold. Otherwise use the allocation with sole failure
$t\to c$.
\end{proof}

This corollary can use a different allocation from the one realizing
the prescribed cycle.

\section{Necessary conditions for a counterexample}\label{sec:obstruction}

We now prove Theorem~\ref{thm:ten}. All four valuations are additive.
It suffices to treat exactly ten goods with distinct subset sums. We
use Section~\ref{sec:offers} for genericity and at the end discard
zero-valued padding goods in smaller instances. Suppose toward a
contradiction that there is no complete EFX allocation.

\begin{figure}[!htbp]
\centering
\begin{tikzpicture}[x=1cm,y=1cm,font=\small,
  stage/.style={draw=navy,rounded corners=2pt,fill=cloud,align=center,
    inner sep=5pt,minimum height=8mm},
  branch/.style={stage,text width=6.6cm,minimum height=19mm}]
\node[stage,text width=11.8cm] (start) at (0,0)
  {\textbf{Suppose ten goods admit no complete EFX allocation.}\\
   By Theorem~\ref{thm:complete}, no favorite offer has a complete witness.};
\node[stage,text width=10.9cm] (size) at (0,-1.43)
  {Each chooser's favorite offer has two or three goods
   (Section~\ref{sec:obstruction}).};
\draw[wire] (start)--(size);
\node[branch] (one) at (-3.73,-3.28)
  {\textbf{Some favorite offer has two goods}\\
   Use one chooser's witness.\\
   Test $4$ cases, then $22$ more
   (\S\ref{sec:single}).};
\node[branch] (two) at (3.73,-3.28)
  {\textbf{All favorite offers have three goods}\\
   Combine two choosers' witnesses.\\
   Of $1{,}186{,}560$ pairs, $814$ survive linear elimination
   (\S\ref{sec:couple} and \S\ref{sec:tests}).};
\draw[draw=sea,thick] (size.south)--(0,-2.08);
\draw[wire] (0,-2.08) -| (one.north);
\draw[wire] (0,-2.08) -| (two.north);
\node[result,text width=12.3cm,inner sep=5pt] (end) at (0,-5.45)
  {Exact arithmetic rules out all $26+814$ cases (Section~\ref{sec:tests}).\\
   \textbf{A complete $K_4$-EFX allocation exists.}};
\draw[wire] (one.south)--(one.south |- end.north);
\draw[wire] (two.south)--(two.south |- end.north);
\end{tikzpicture}
\caption{The first four exclusions on the left fix the envied bundle $T$
for that chooser. On the right the two witnesses share one valuation
matrix. Appendix~\ref{app:replay} explains how to reproduce the checks.}
\label{fig:ten}
\end{figure}
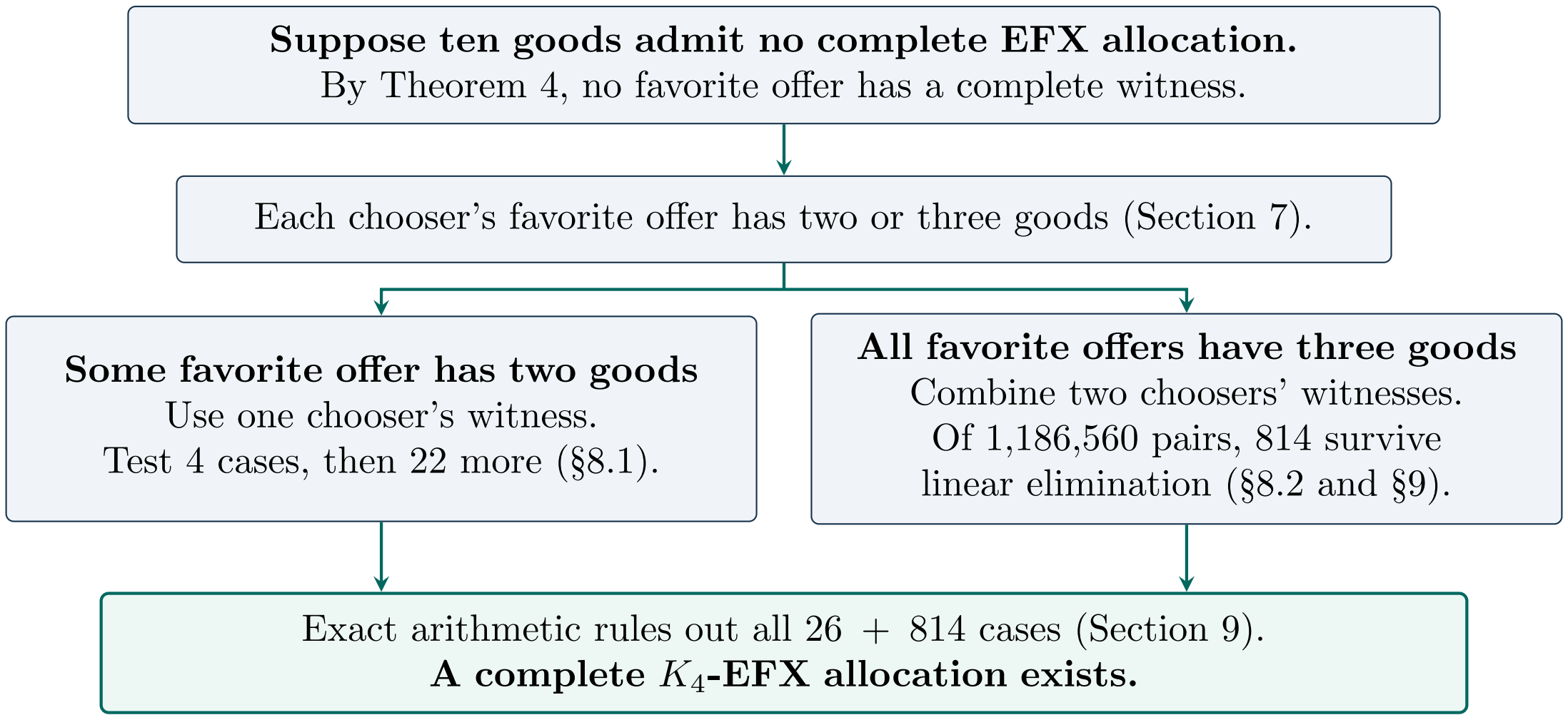

For each chooser $c$, write $\F_c$ for the family defined by the
other three agents, $S_c$ for the unique favorite offer of $c$, and
$m_c=c(S_c)$. In any EFX assignment, even with unassigned goods,
agent $i$ receives utility at most $m_i$, since the other three
holdings witness her bundle. Moreover, a complete witness for
any $S_c$ would yield complete EFX by Theorem~\ref{thm:complete}
and the choice of $S_c$. Hence
\begin{equation}\label{eq:allfail}
     \text{For every chooser $c$, the offer $S_c$ has no complete witness.}
\end{equation}
Figure~\ref{fig:ten} summarizes the argument that follows.

\subsection{What one chooser supplies}\label{sec:profile}
Fix $S=S_c$ and take \emph{any} extremal witness as defined in
Section~\ref{sec:offers}. There is no extra priority for the center
$d$ in this selection. Let $e,n,t$ and $g$ be as in
Lemma~\ref{lem:triangle}. Use the sets $U,V$ constructed in
Appendix~\ref{s:arrowproof} and write
\[
 E=UL,\qquad N=VH,\qquad K=U+g,\qquad F=V+g,\qquad R=EN+g .
\]
All five blocks $U,L,V,H,T$ are nonempty. The following consequences
of Appendix~\ref{app:triangle} will enter the finite tests.
\[
\begin{aligned}
 e(H)&>e(L)>e(g),& n(H)&>n(g)>n(L),& t(g)&>\max\{t(H),t(L)\},\\
 e(U)&>e(V),& n(U)&>n(V),&t(V)&>t(U),\\
 e(U)&>\rho_e(T),&&&t(V)&>\rho_t(T).
\end{aligned}
\]

Every good of \(T\) is worth more than \(g\) to \(t\). Also \(t(VL)<t(T)\). There is a proper subset \(W\subsetneq UH\), minimal for \(e(W)>e(T)\), with \(n(W)<u_n\) and \(t(W)<u_t\). It meets both \(U\) and \(H\), so \(|UH|\ge3\) and at least seven goods lie outside \(S\).

Indeed, \eqref{eq:basic} and \eqref{eq:heavy} give the first line.
For the next line use $e(E)>e(N)$ with $e(H)>e(L)$,
$n(K)>n(N)$ with $n(H)>n(g)$, and $t(F)>t(K)$. The last line follows from \eqref{eq:key} for singletons
and from $t(F)>t(T)$ with $g$ cheaper than every good of $T$.
The bound on $t(VL)$ is proved in Appendix~\ref{s:replace}.
A proper $W$ exists by \eqref{eq:heavy}. Agent $e$ prefers $T$
to each of $U,H$. If $n(W)>u_n$, then $(T,W,F)$ improves everyone,
since $e(T)\ge\rho_e(W)$ by minimality and $t(UH)<t(K)<u_t$.
Thus $n(W)<u_n$, and $t(W)<u_t$ follows from the same bound on $UH$.

\lead{The cut bounds.}
By Lemma~\ref{lem:endpoint} and \eqref{eq:strongcut},
\begin{equation}\label{ten:1}
 p_j\ge\rho_j(S)>\max\{j(K),j(N),j(R)/2,\rho_j(T)\}\quad(j=e,t).
\end{equation}
In particular $2e(E)>e(R)$, giving $e(E)>e(N+g)$.
The offers $P,Q$ in the two-budget EFX cut partition $R$, so
$2c(S)>c(P)+c(Q)=c(R)$. The offers $E,N,T,K$ and all deletions
of $T+g$ are strictly worse than $S$ for $c$.
If $|S|=2$, replacing either item by $g$ also gives an offer, since
none of the original three owners X-envies $S$ and each prefers
her holding to $g$. Thus $c$ values each item of $S$ above $g$ in this case.

\lead{Pareto extension at fixed floors.}
Giving $S$ to $c$ alongside the extremal witness yields EFX with
only $g$ unassigned, since $E,N,T$ are offers. Starting with any
witness meeting the same utility floors, maximize the sum of the
three actual utilities subject to weakly improving each one.
The result is an extremal witness. Giving $S$ to $c$ therefore
restores EFX for all four agents. This works for \emph{every}
Pareto-maximal capped vector. From an arbitrary witness we can first dominate
its capped vector by a Pareto-maximal capped vector. This step
preserves only the capped guarantees.

\subsection{Improving both endpoints}\label{sec:table}
Fix $x\in L$ and put $J=T+x$. We will reassign the following three
sets in different combinations.
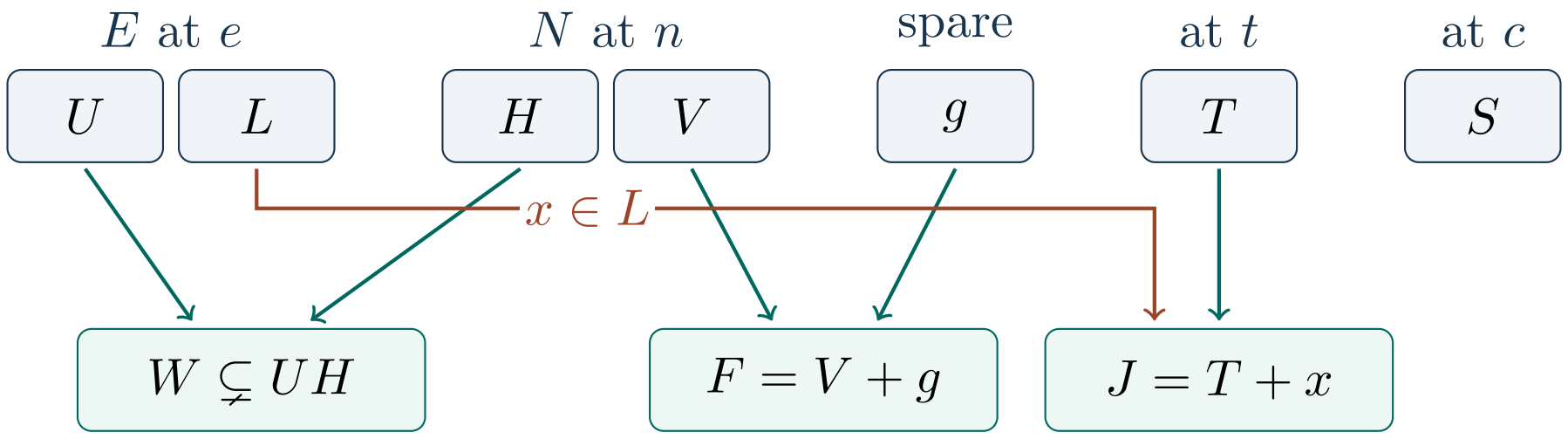
\begin{center}
\begin{tikzpicture}[x=1cm,y=1cm]
\foreach \x/\n/\y in {0/U/e,1.3/L/e,3.3/H/n,4.6/V/n,6.6/g/\ast,8.6/T/t,10.6/S/c}{
  \draw[rounded corners=3pt,draw=navy,fill=cloud] (\x,0) rectangle +(1.18,.7);
  \node at (\x+.59,.35) {$\n$};
}
\node[above,text=navy] at (1.24,.74) {$E$ at $e$};
\node[above,text=navy] at (4.54,.74) {$N$ at $n$};
\node[above,text=navy] at (7.19,.74) {spare};
\node[above,text=navy] at (9.19,.74) {at $t$};
\node[above,text=navy] at (11.19,.74) {at $c$};
\foreach \x/\entry in {1.85/{W\subsetneq UH},6.19/{F=V+g},9.19/{J=T+x}}{
 \node[draw=sea,fill=pale,minimum height=22pt,minimum width=75pt,rounded corners=3pt] at (\x,-1.65) {$\entry$};
}
\foreach \x/\y in {.59/1.4,3.89/2.3,5.19/5.8,7.19/6.6,9.19/9.19}{
 \draw[->,thick,sea] (\x,-.05) -- (\y,-1.2);
}
\draw[->,thick,red] (1.89,-.05) -- (1.89,-.35) -- (8.7,-.35) -- (8.7,-1.2);
\node[fill=white,text=red,inner sep=1pt] at (4.4,-.35) {$x\in L$};
\end{tikzpicture}
\end{center}
\smal{Only part of $UH$ goes to $W$. The three new bundles need not use every good.}
\[\mathcal B=\{W,F,J\}.\]

Any two of these bundles can be given to $e,t$ so that both
are X-content with respect to all three bundles and $S$, and
each strictly prefers her new bundle to $T$.

\begin{longtable}[]{@{}l@{\qquad\qquad}c@{\qquad\qquad}c@{}}
\toprule\noalign{}
Set left over & \(e\) & \(t\) \\
\midrule\noalign{}
\endhead
\bottomrule\noalign{}
\endlastfoot
\(W\) & \(J\) & \(F\) \\
\(F\) & \(W\) & \(J\) \\
\(J\) & \(W\) & \(F\) \\
\end{longtable}

Indeed, for $j=e,t$ we have
$j(T)\ge\max\{\rho_j(W),\rho_j(F),\rho_j(S)\}$ by minimality of $W$
and the bounds in Lemmas~\ref{lem:triangle} and~\ref{lem:endpoint}.
In each row of the table both owners strictly prefer their assigned
bundles to $T$. Moreover \(e(T)>e(U)+e(L)>\rho_e(T)+e(x)\) and \(t(x)<t(g)\), so \(\rho_j(J)=j(T)\) for \(j=e,t\). When $T$ is a singleton the same table works for any $x$ outside $S,W,F,T$. Indeed both endpoints prefer $T$ to each good of $E,N$ and to the spare.

\begin{proposition}\label{prop:beats} In some partial four-agent EFX allocation, \(e\) and \(t\) simultaneously obtain more than \(e(T)\) and \(t(T)\).

\end{proposition}
\begin{proof} Let \(B_n^\star\) be \(n\)'s favorite in \(\mathcal B\). If \(n(B_n^\star)\ge p_n\), give it to \(n\) and use the table. The table holders have improved on their original holdings,
and $n$ is X-content with respect to $S$ since $n(B_n^\star)\ge p_n\ge\rho_n(S)$.
Pareto extension at fixed floors therefore preserves both strict improvements.

Otherwise \(n(S)>n(B_n^\star)\). Take \(D\subseteq S\) inclusion-minimal with \(n(D)>n(B_n^\star)\). In particular $n$ prefers $D$ to all three bundles and \(\rho_n(D)\le n(B_n^\star)\). Let \(B_c^\star\) be \(c\)'s favorite in \(\mathcal B\).

\begin{itemize}
\tightlist
\item
  If \(c(B_c^\star)\ge\rho_c(D)\), give \(B_c^\star\) to \(c\) and \(D\) to \(n\).
\item
  Otherwise, choose \(y\in D\) with \(c(D-y)>c(B_c^\star)\). Give \(D-y\) to \(c\) and \(B_n^\star\) to \(n\).
\end{itemize}

Use the table for $e,t$ in both cases. Agents $n,c$ are mutually
EFX and neither X-envies any of the three bundles in $\mathcal B$.
In the second case $n(D-y)\le n(B_n^\star)$ by minimality, while $c$
prefers $D-y$ to all three bundles. Agents $e,t$ remain X-content
with respect to every subset of $S$. This proves the claim.
\end{proof}

\subsection{Comparing favorite offers with witness bundles}\label{sec:sep}
\begin{proposition}\label{prop:sep}
Under \eqref{eq:allfail}, for every extremal witness of every chooser,
\begin{equation}\label{ten:2}
 i(B)<m_i\qquad(i\in\{c,e,n,t\},\ B\in\{E,N,T,\{g\}\}).
\end{equation}
\end{proposition}
\begin{proof}
Proposition~\ref{prop:beats} gives the assertion for \(e,t\) since \(T\) is their favorite of \(E,N,T\) and both prefer it to \(g\). For \(c\), use Lemma~\ref{lem:endpoint} and the fact that \(g\) alone is an offer. Equality \(S=\{g\}\) is impossible by disjointness. Since $n$ prefers $N$ to $E,T,g$ and the extremal witness with
$S$ assigned to $c$ is EFX, it remains to rule out $n(N)=m_n$.

Suppose \(N=S_n\). When \(n\) is chooser, the other three holdings \(E,T,S\) are already strictly preferred by their owners to \(N\). Hence this witness reaches every cap. Apply Pareto extension at fixed floors for \(n\) to weakly improve all three uncapped utilities. After extension, giving $N$ to $n$ restores EFX for all four agents. Since \(c\) was already at \(m_c\), her bundle remains \(S\). The old triangle outside \(S\) was Pareto maximal, so \(E,T\) also remain unchanged.

The same allocation now gives an extremal witness for each of
two choosers. In the triangle outside $N$ the envy edge $e\to t$
persists, so $c$ is the bystander. Applying \eqref{ten:1} to $e$ for
each choice of chooser gives

\[e(S)>e(N)\qquad\text{and}\qquad e(N)>e(S),\]

a contradiction.
\end{proof}

\lead{The size of a favorite offer.}
A singleton $S$ would give $\rho_e(S)=0$, contrary to \eqref{ten:1}.
At least seven goods lie outside $S$ by the bound on $UH$.
Consequently $2\le |S|\le3$.

\subsection{When the envied bundle is fixed}\label{sec:fixed}
Suppose that for a fixed chooser all extremal witnesses, across all
Pareto-maximal capped vectors, have the same envied bundle $T$.
Its owner may vary.

For every triple $\mathcal B$ from the table in Section~\ref{sec:table},

\begin{equation}\label{ten:3}p_n>\max_{B\in\mathcal B}n(B),\qquad c(S)>\max_{B\in\mathcal B}c(B). \end{equation}

Let $B_n^\star$ be $n$'s favorite in $\mathcal B$. If $n(B_n^\star)\ge p_n$,
give $B_n^\star$ to $n$ and use the corresponding row of the table.
All three agents now strictly prefer their holdings to $T$, since
$n(B_n^\star)\ge n(J)>n(T)$. Pareto extension at fixed floors preserves
these inequalities, yet one agent must hold $T$. This proves the
first bound. In particular $n(S)>n(B_n^\star)$. Give $S$ to $n$ and
use any row of the table for $e,t$. Agent $n$ prefers $S$ to all
three bundles, so this witnesses the bundle left over. Thus each
member of $\mathcal B$ is an offer distinct from $S$, giving the
second bound by the choice of $S$.

\section{From ten goods to a finite family of cases}\label{sec:enum}
A \emph{witness configuration} records the roles $e,n,t,c$, the
blocks $U,L,V,H,T,S$, the spare $g$, and the subset $W$. It records
no numerical valuations. A single configuration gives necessary
inequalities for one chooser. For two different choosers we must
satisfy both sets of inequalities with the same four valuations.

\subsection{Ruling out a two-good favorite offer}\label{sec:single}

Section~\ref{sec:obstruction} gives $2\le |S|\le3$. For $|S|=2$ write $S=\{s,r\}$ and record
\[
           (|U|,|L|,|V|,|H|,|T|),\qquad (|W\cap U|,|W\cap H|).
\]
The first five numbers are positive and sum to seven, since $g$ is separate. Also $|UH|\ge3$. Within the blocks only membership in $W$ matters. The following count is up to renaming goods. For any fixed sizes let $a=|W\cap U|$, $b=|W\cap H|$. We enumerate $1\le a\le |U|,\ 1\le b\le |H|$ except $(a,b)=(|U|,|H|)$.
\begin{center}
\begin{tabular}{@{}lcc@{}}\toprule
Possibilities & Sizes with $W$ & Including orders of $S$\\\midrule
$|T|=2$ & 2 & 4\\
$|L|=2$ or $|V|=2$ & 4 & 8\\
$|UH|=4$, with $|T|=|L|=|V|=1$ & 7 & 14\\\bottomrule
\end{tabular}
\end{center}
In the last row $(|U|,|H|)=(3,1),(2,2),(1,3)$ give $2,3,2$ options, since $W$ meets both blocks and misses at least one good of their union. Name the cheaper of $s,r$ for $e$ first. Row $t$ has two possible orders. No order on these goods is prescribed for $n$ or $c$.

\subsubsection*{The order of the exclusions matters}
\lab{Step 1.} First test the four cases with $|T|=2$. Use Section~\ref{sec:profile}, Appendix~\ref{app:triangle}, optimality of $S$, and the cut bounds in \eqref{ten:1}. The candidate reassignments in Section~\ref{sec:tests} give a contradiction in all four cases. In particular this step does not assume that the envied bundle is fixed and uses no inequalities from \eqref{ten:3}.

\lab{Step 2.} Now for the same chooser every extremal witness has a singleton $T$. For each endpoint the good in $T$ is her \emph{favorite good}, the one she ranks first among \emph{all} goods. Indeed $e,t$ prefer $T$ to $E,N,g$ and strictly prefer their original holdings to each singleton in $S$ by EFX and nondegeneracy. Two pairs of endpoints among three agents must intersect. A common endpoint has only one favorite good, so $T$ is fixed.

Apply \eqref{ten:3} with $J=T+y$ for \emph{each} $y\in R\setminus(WF)$. This gives
\begin{equation}\label{ten:5}
 \min\{n(S),n(N)\}>\max\{n(W),n(F),n(T+y)\},\qquad
 c(S)>\max\{c(W),c(F),c(T+y)\}.
\end{equation}
Together with these constraints, the candidate reassignments rule out all 22 cases. Hence every chooser must have a three-good favorite offer.

\subsubsection*{From examples to exact exclusions}
An attempted counterexample is a single matrix of values. A reallocation defeating it depends on just a few comparisons. We keep the proposed bundles, discard the sample matrix and ask for all the comparisons that could prevent that reallocation. A contradiction among these alternatives can eliminate a whole region of real valuations. The final check uses only the bundles and the hypotheses stated here.
\subsection{Combining two witness configurations}\label{sec:couple}

Seven goods remain outside each $S$. We have singleton $L,V,T$
and $|UH|=3$. Write $W=\{a,h\}$ with $a\in U$ and $h\in H$. Here
$a$ labels a good, and agents will be numbered below. The remaining
good $z$ of $UH$ belongs to either $U$ or $H$. Both endpoints rank
the unique good $x$ of $T$ first, since they prefer their holdings
to each singleton in $S$ by EFX. As in Step~2 above, the singleton
$T$ is therefore fixed for each chooser and \eqref{ten:5} holds again.

Choose one extremal witness for each chooser. Join each chooser to her bystander by an undirected \emph{chooser--bystander edge}. The other two agents are the endpoints of the envy edge. Every triple contains two agents with the same favorite good. Thus grouping agents by favorite good gives group sizes $2+2$, $3+1$ or $4$.

\subsubsection*{Which two witnesses must coexist?}
Label the first configuration $(e,n,t,c)=(0,1,2,3)$. In the second configuration agent 1 is always an endpoint of the envy edge. Either order of the two endpoints is allowed.

\lab{Two pairs.} Pick any first chooser. Agents $0,2$ rank $x$ first, and $1,3$ rank a different good $y$ first. Take agent 2 as second chooser. The second envy edge must join $1,3$, leaving 0 as the bystander.

\lab{Three agents with the same favorite good.} Choose the outlier as 3. For chooser 0, agents $1,2$ must be the endpoints and agent 3 the bystander. The check leaves the favorite good of 3 unrestricted, so this case also handles the star below.

\lab{Four agents with the same favorite good.} If two chooser--bystander edges are disjoint, use those two witnesses. The second chooser is 0 or 2, with the other as bystander and $1,3$ as endpoints. Otherwise the edges are pairwise intersecting and cover all four agents. They form a star, since a triangle would omit a vertex. Choose its center as 3 and then use chooser 0 as in the preceding case.

\subsubsection*{Enumerating the goods}
Fix the first labels $(a,z,l,v,h,x,s_1,s_2,g,s_3)$ in that order. The first $S$ consists of the $s_j$. In the two-pair case $y$ has seven possible positions by symmetry. Enumerate all permutations for the second configuration consistent with the prescribed favorite good, and both locations of its $z$. Sort its three offer slots. Rename interchangeable members of the first $S$ in order of appearance, reading the three second-offer slots together. If $y\in S$ its label stays fixed. This removes only relabelings. In particular the two goods in
$R\setminus(WF)$ are $l$ and $z$, where $l$ denotes the sole
member of $L$.

Each pair must obey both configurations' inequalities and \eqref{ten:2} for each chooser looking at the other's holdings. The exact calculation in Section~\ref{sec:tests} excludes every pair.
\section{The finite verification}\label{sec:tests}

Each \emph{candidate reassignment} consists of four disjoint bundles
in the order $(e,n,t,c)$ of the indicated witness configuration.
The verification files call these reassignments \emph{trials}.
For each reassignment we form a disjunction listing all possible
reasons for failure, according to its type below.

\begin{center}\small
\begin{tabular}{@{}clrr@{}}\toprule
Type & Successful reassignment & Single cases & Paired cases\\\midrule
0 & Complete EFX for all four & 1,233 & 1,224\\
1 & Partial triangle EFX, ordinary Pareto improvement & 502 & 4,380\\
2 & Complete witness for $S$ meeting the three utility floors & 36 & 87\\
3 & Witness giving a Pareto improvement in capped utilities & 25 & 14\\
4 & Witness for an offer strictly preferred by $c$ & 483 & 1,424\\\midrule
& Total reassignments & 2,279 & 7,129\\\bottomrule
\end{tabular}
\end{center}

A type 0 reassignment fails exactly when some agent X-envies another agent's bundle. Types 2 and 3 require a witness for $S$ meeting all three utility floors. An agent $i$ misses her floor if she receives less than \emph{both} $i(S)$ and her old utility. Type 3 also requires a strict increase in at least one capped utility. In type 4 the offering agents must be mutually EFX and none may X-envy the proposed offer. The chooser need only prefer it to $S$. The validator reconstructs these tests from the proposed bundles.

\subsubsection*{The paired cases}
Of $1{,}186{,}560$ pairs, $1{,}162{,}575$ fail linear feasibility.
For each rejection, the C++ program checks nonnegative integer
multipliers, not all zero, for the strict comparisons written with
zero on the right and the larger side on the left. The weighted sum
must be strictly positive, yet all its coefficients are nonpositive
and item values are positive. Another $22{,}948$ pairs force a type 1
improvement and $223$ force a type 2 completion. Sample values only
propose moves. To justify a move the program checks every required
implication by the same exact infeasibility test. This leaves $814$ pairs.

\subsubsection*{Checking the disjunctions}
For each of the 26 single configurations and 814 surviving pairs
we conjoin the structural constraints with the failure of every listed reassignment.
All 840 formulas are unsatisfiable over the reals. One check uses Z3
with unit margins, since finitely many strict homogeneous inequalities
can be scaled to margins of at least one. The other uses strict
inequalities directly in cvc5. Both use the same linear elimination step,
inventory and candidate reassignments. The proof relies on the checkers and
solvers. Appendix~\ref{app:replay} gives an example and replay instructions.

\subsection{The precise finite tests}
Each good has a positive real weight for each agent. For EFX from
$B$ toward $A$ we test $i(B)>i(A-y)$ whenever $y\in A$ and
$B\ne A-y$. Identical sets automatically satisfy the comparison.
No sampled valuations enter the tests.

Use the blocks of Section~\ref{sec:profile} and put $B_e=E,B_n=N,B_t=T$.
\begin{itemize}\tightlist
\item For $i=e,n,t$, agent $i$ holding $B_i$ is X-content with
respect to $E,N,T,S,K,F$. She strictly prefers $B_i$ to $g$ and
to every $T-y+g$ for $y\in T$.
\item The envier $e$, the bystander $n$ and the envied agent $t$
satisfy the following additional comparisons.
\[
\begin{array}{c@{\quad}l}
\toprule
\text{Agent}&\text{Necessary inequalities}\\\midrule
e&e(W)>e(T)\ge\rho_e(W),\quad e(T)>e(E)>\max\{e(N+g),e(K),e(F)\}\\
 &e(H)>e(L)>e(g),\qquad e(U)>\max\{e(V),\rho_e(T)\}\\[3pt]
n&n(K)>n(N)>\max\{n(E),n(T),n(W),n(F)\}\\
 &n(H)>n(g)>n(L),\qquad n(U)>n(V)\\[3pt]
t&t(F)>t(T)>\max\{t(K),t(E),t(N),t(W),t(VL)\}\\
 &t(g)>\max\{t(H),t(L)\},\qquad t(V)>\max\{t(U),\rho_t(T)\}\\
\bottomrule
\end{array}
\]
\item For each endpoint $j=e,t$ some deletion of $S$ has value above
$\max\{j(K),j(N),j(R)/2\}$ by \eqref{ten:1}. For $|S|=2$ we specify
the cheaper good for each endpoint. For $|S|=3$ this is a disjunction
over deletions. The chooser strictly prefers $S$ to $E,N,T,K,g$
and every deletion of $T+g$, and $c(S)>c(R)/2$. If $|S|=2$, $c$
values each member above $g$.
\item For a singleton $T$ add \eqref{ten:5}, using every indicated $y$. For paired configurations add the prescribed favorite goods and the strict comparisons \eqref{ten:2} of each chooser against the other configuration.
\end{itemize}
The linear elimination step in \texttt{profiles.cpp} uses only necessary comparisons. For $i=e,t$ we have $\min\{i(B_i),i(S)\}>\max\{i(K),i(N),i(R)/2\}$ by EFX and \eqref{ten:1}. Also $t(S)>t(K)>\max\{t(E),t(W)\}$ since $t(L),t(H)<t(g)$. It is harmless to omit necessary comparisons in an infeasibility test.

Let $A_i$ be the new bundle of offering agent $i$ in a candidate reassignment and put
$\Delta=\{i\in\{e,n,t\}:A_i\ne B_i\}$. Reassignments of types 1 and 3
require $\Delta\ne\varnothing$. A failure of Pareto improvement requires $i(B_i)>i(A_i)$ for some $i\in \Delta$. Type 2 or 3 can fail to meet the utility floors only if some $i\in \Delta$ satisfies
\[
                 i(A_i)<i(S)\quad\text{and}\quad i(A_i)<i(B_i).
\]
For type 3 the failure to improve any capped coordinate is
\[
              \bigwedge_{i\in \Delta}
              \big(i(B_i)>i(S)\ \lor\ i(B_i)>i(A_i)\big).
\]
In each case add the possible failed EFX tests as alternatives. For type 4 the proposed offer $Q$ differs from $S$, and the alternative to a failed EFX test is $c(S)>c(Q)$. All strict tests compare distinct bundles under nondegeneracy.

\lab{Why a short list suffices.} For a case $\pi$ let $D_\pi$ be its constraints above and let $L_\pi$ index the listed candidate reassignments. Write $F_{\pi,r}$ for the disjunction of the possible reasons why reassignment $r$ fails. Any counterexample realizing $\pi$ must satisfy
\[
                    D_\pi\ \land\ \bigwedge_{r\in L_\pi} F_{\pi,r}.
\]
The list $L_\pi$ need not include every candidate reassignment. It suffices to check that this formula is unsatisfiable. We must exhaust the cases $\pi$ and validate each listed reassignment. We need not reproduce the heuristic that found $L_\pi$.

\begin{proof}[Proof of Theorem~\ref{thm:ten}]
If a ten-good counterexample exists, then
\eqref{eq:allfail} holds. Each favorite offer has two or three goods.
The four single cases with $|T|=2$ have no feasible valuation by
the first test, which does not assume a fixed envied bundle. Consequently
\eqref{ten:5} is valid for the remaining 22 single cases. The
second test excludes all of them. With all favorite offers of size three,
the role and symmetry argument of Section~\ref{sec:couple} forces
at least one of the enumerated pairs. None survives the linear
elimination step and the final disjunction tests together. This contradicts
the assumed counterexample. The genericity reduction gives the
nonnegative case. If there are fewer than ten goods, pad with goods
of zero value to every agent and then delete them from the resulting
allocation. All comparisons for real goods are preserved.
\end{proof}

\section*{Declaration of AI usage}
The argument and writing in this work were developed over an extended period using multiple AI tools.  Some of the proofs have been checked by the author. The present version is subject to a possible future revision.

\begingroup
\raggedright
\bibliographystyle{alpha}
\bibliography{EFXbib}

@article{nash,
  author = {Ioannis Caragiannis and David Kurokawa and Herv{\'e} Moulin and Ariel D. Procaccia and Nisarg Shah and Junxing Wang},
  title = {The Unreasonable Fairness of Maximum {Nash} Welfare},
  journal = {ACM Transactions on Economics and Computation},
  volume = {7}, number = {3}, pages = {12:1--12:32}, year = {2019},
  doi = {10.1145/3355902},
  note = {\url{https://doi.org/10.1145/3355902}}
}

@article{plaut,
  author = {Benjamin Plaut and Tim Roughgarden},
  title = {Almost Envy-Freeness with General Valuations},
  journal = {SIAM Journal on Discrete Mathematics},
  volume = {34}, number = {2}, pages = {1039--1068}, year = {2020},
  doi = {10.1137/19M124397X},
  note = {\url{https://doi.org/10.1137/19M124397X}}
}

@article{three,
  author = {Bhaskar Ray Chaudhury and Jugal Garg and Kurt Mehlhorn},
  title = {{EFX} Exists for Three Agents},
  journal = {Journal of the ACM},
  volume = {71}, number = {1}, pages = {4:1--4:27}, year = {2024},
  doi = {10.1145/3616009},
  note = {\url{https://doi.org/10.1145/3616009}. Preprint at \url{https://arxiv.org/abs/2002.05119v3}}
}

@article{simple,
  author = {Hannaneh Akrami and Noga Alon and Bhaskar Ray Chaudhury and Jugal Garg and Kurt Mehlhorn and Ruta Mehta},
  title = {{EFX}: A Simpler Approach and an (Almost) Optimal Guarantee via Rainbow Cycle Number},
  journal = {Operations Research},
  volume = {73}, number = {2}, pages = {738--751}, year = {2025},
  doi = {10.1287/opre.2023.0433},
  note = {\url{https://doi.org/10.1287/opre.2023.0433}}
}

@article{mahara,
  author = {Ryoga Mahara},
  title = {Extension of Additive Valuations to General Valuations on the Existence of {EFX}},
  journal = {Mathematics of Operations Research},
  volume = {49}, number = {2}, pages = {1263--1277}, year = {2024},
  doi = {10.1287/moor.2022.0044},
  note = {\url{https://doi.org/10.1287/moor.2022.0044}}
}

@inproceedings{types,
  author = {Vishwa {Prakash HV} and Pratik Ghosal and Prajakta Nimbhorkar and Nithin Varma},
  title = {{EFX} Exists for Three Types of Agents},
  booktitle = {Proceedings of the 26th ACM Conference on Economics and Computation},
  pages = {101--128}, year = {2025},
  doi = {10.1145/3736252.3742509},
  note = {\url{https://doi.org/10.1145/3736252.3742509}}
}

@misc{negative,
  author = {Hannaneh Akrami and Simon Mackenzie and Alexander Mayorov and Kurt Mehlhorn and Shreyas Srinivas and Mashbat Suzuki and Christoph Weidenbach},
  title = {{EFX} Need Not Exist},
  year = {2026}, howpublished = {arXiv:2604.18216},
  note = {\url{https://arxiv.org/abs/2604.18216}}
}

@inproceedings{graph,
  author = {Justin Payan and Rik Sengupta and Vignesh Viswanathan},
  title = {Relaxations of Envy-Freeness Over Graphs: Extended Abstract},
  booktitle = {Proceedings of the 22nd International Conference on Autonomous Agents and Multiagent Systems},
  year = {2023}, pages = {2652--2654},
  note = {Full version at \url{https://arxiv.org/abs/2202.10946v2}}
}

@misc{draft,
  author = {Marcin Anholcer and Maciej Bartkowiak and Bart{\l}omiej Bosek and Jaros{\l}aw Grytczuk},
  title = {First In, Last Out: Fair Drafts along a Line and in the Long Run},
  year = {2026}, howpublished = {arXiv:2612.02800v1},
  note = {\url{https://arxiv.org/abs/2612.02800v1}}
}

@article{almost,
  author = {Ben Berger and Avi Cohen and Michal Feldman and Amos Fiat},
  title = {Almost Full {EFX} Exists for Four Agents},
  journal = {Proceedings of the AAAI Conference on Artificial Intelligence},
  volume = {36}, number = {5}, pages = {4826--4833}, year = {2022},
  doi = {10.1609/aaai.v36i5.20410},
  note = {\url{https://doi.org/10.1609/aaai.v36i5.20410}}
}

@inproceedings{approx,
  author = {Georgios Amanatidis and Aris Filos-Ratsikas and Alkmini Sgouritsa},
  title = {Pushing the Frontier on Approximate {EFX} Allocations},
  booktitle = {Proceedings of the 25th ACM Conference on Economics and Computation},
  pages = {1268--1286}, year = {2024},
  doi = {10.1145/3670865.3673582},
  note = {\url{https://doi.org/10.1145/3670865.3673582}}
}

@article{two,
  author = {Arash Ashuri and Vasilis Gkatzelis and Alkmini Sgouritsa},
  title = {{EF2X} Exists for Four Agents},
  journal = {Proceedings of the AAAI Conference on Artificial Intelligence},
  volume = {39}, number = {13}, pages = {13555--13563}, year = {2025},
  doi = {10.1609/aaai.v39i13.33480},
  note = {\url{https://doi.org/10.1609/aaai.v39i13.33480}}
}

@misc{threshold,
  author = {Guanyu Cui and Zihe Wang and Zhewei Wei},
  title = {The Exact Threshold for {EFX} with Monotone Valuations},
  year = {2026}, howpublished = {arXiv:2612.20620},
  note = {\url{https://arxiv.org/abs/2612.20620}}
}

@misc{nine,
  author = {Eyad Alkassar and Mahmoud Fouz and Kurt Mehlhorn},
  title = {Complete {EFX} Allocations Exist for Four Additive Agents and Up to Nine Goods},
  year = {2026}, howpublished = {arXiv:2608.08590},
  note = {\url{https://arxiv.org/abs/2608.08590}}
}

@misc{fifteen,
  author = {Tohid Atashbar},
  title = {{EFX} Allocations for Three Types of Goods: Exact Certificates for Four Agents up to 15 Goods, Five Agents up to 12 Goods and Six Agents up to 10 Goods},
  year = {2026}, howpublished = {Hexagon preprint 2612.00537v1},
  note = {\url{https://hexagonmath.org/2612.00537v1}}
}

@misc{compatible,
  author = {Eyad Alkassar and Arash Ashuri and Mahmoud Fouz and Kurt Mehlhorn},
  title = {{EFX} Exists for Three Agents with One General Valuation and Two Compatible Valuations},
  year = {2026}, howpublished = {arXiv:2611.37774v2},
  note = {\url{https://arxiv.org/pdf/2611.37774v2}}
}

@misc{menu,
  author = {{Prove2Me}},
  title = {{EFX} for Four Agents and up to Ten Goods with Two Bivalued Agents},
  howpublished = {Formalization project led by Mahmoud Fakhry},
  note = {\href{https://prove2.me/missions/EFX_for_four_agents_and_up_to_ten_goods_with_two_bivalued_agents}{Project description and formalization targets}, accessed 22 December 2026}
}
\endgroup
\appendix

\section{Proof of Lemma~\ref{lem:triangle}}\label{app:triangle}
\subsection{Minimal desired bundles and sources}\label{s:source}

\noindent We work on the three agents' ground set alone, under the assumption of distinct
subset sums of Section~\ref{sec:offers}. Fix an EFX
assignment $X$ with a spare, Pareto maximal among all EFX
assignments including complete ones. Write $u_i=i(X_i)$. For the
minimal desired bundles of Section~\ref{sec:diag} we use thresholds
$u_i$, unless otherwise specified.

\lead{An exchange between two agents subject to a third agent's EFX constraint.}
Let $P,Q,G,H$ be pairwise disjoint. Suppose
\[
 i(PG)>u_i\ge i(QG),\qquad j(QG)>u_j\ge j(PG).
\]
Suppose a third agent with additive valuation $w$ values each of
$PG,QG,PH,QH$ at most $p$. If either $i$ or $j$ desires $PH$ or $QH$,
we can assign them disjoint bundles from these goods so that both
strictly improve and are mutually EFX. The third agent, with utility
$p$, will be X-content with respect to both bundles.

\lead{Proof.}
Choose $L\subseteq H$ inclusion-minimal such that $PL$ or $QL$ is
desired by at least one of $i,j$. Use minimal desired bundles for
the two agents jointly. If $i$ desires such a bundle in $PL$, give it
to $i$ and give $QG$ to $j$. Agent $i$ does not envy $QG$ and $j$
does not X-envy the minimal desired bundle. The symmetric choice works
when $j$ desires such a bundle in $QL$.

Otherwise both sides have minimal desired bundles. Indeed, if $j$ desires
one in $PL$, then $j(Q)>j(P)$ implies that $j$ desires $QL$, and conversely
for $i$ on the other side. By minimality of $L$ the subsets have the
form $P'L$ desired only by $j$, and $Q'L$ desired only by $i$. Hence
$i(Q')>i(P')$ and $j(P')>j(Q')$. If $w(P')\le w(Q')$, assign
$Q'L$ to $i$ and $(Q\setminus Q')P'G$ to $j$. The second bundle
improves on $QG$ for $j$, has $w$-value at most $w(QG)$, and is
worth less than $i(QG)$ to $i$. The first lies in $QH$ and $j$
does not X-envy it by minimality. Interchange the two sides if
$w(P')>w(Q')$. \done

\lead{Envy paths.}
Every owned bundle is nonempty, since giving a spare to an empty owner
would improve her. In the ordinary envy graph draw $i\to j$ if $i$
desires $X_j$. This graph is acyclic since rotating a cycle would
improve its members and keep EFX.
A source has no incoming envy edge. Fix a spare $g$. For each source $i$, choose a minimal desired bundle inside $X_i+g$. There is a proper
one, since otherwise $i$ could simply take $X_i+g$. Nobody desires a
subset of $X_i$, since $i$ is a source. Nobody desires $\{g\}$
either, since she could take it
instead of her own bundle. We can therefore write
\[
 K_i=U_i+g,\qquad X_i=U_iL_i,\qquad U_i,L_i\ne\varnothing.
\]
By minimality, $\rho_k(K_i)\le u_k$ for every agent $k$. Nobody
reachable from $i$, including $i$, can desire $K_i$. Indeed, for a
path $i=i_0\to\cdots\to i_r$ ending at such an agent, give
$X_{i_{s+1}}$ to $i_s$ for $0\le s<r$ and give $K_i$ to $i_r$.
The original $X_i$ is thus available for forming $K_i$.
Every agent on the path improves and everyone else
keeps her utility. Each bundle is either an old bundle or $K_i$, so all
comparisons hold. This contradicts maximality, also when $r=0$.

In particular there cannot be a unique source. In a finite acyclic
graph, following incoming envy edges backwards from any vertex eventually
reaches a source. A unique source would therefore reach everyone who desires its minimal desired bundle.

\subsection{Exactly one envy edge}\label{s:arrowproof}

\lead{Excluding mutual demand.}
Two sources $i,j$ exhibit \emph{mutual demand} if
$i(K_j)>u_i$ and $j(K_i)>u_j$. Both bundles contain $g$,
so we cannot simply give each agent the bundle she desires.
Instead we replace $g$ in one of them. Suppose mutual demand occurs.
Neither source desires her own minimal desired bundle, so
\[
   i(L_i)>i(g)>i(L_j),\qquad j(L_j)>j(g)>j(L_i).
\]
For example, $i(U_j+g)>u_i\ge i(U_jL_j)$ gives $i(g)>i(L_j)$.
Name the third agent $h$ and relabel so $h(L_i)\le h(L_j)$.
Give $U_jL_i$ to $i$ and $K_i$ to $j$, leaving $h$ unchanged.
Both improve, since $i(U_jL_i)>i(K_j)>u_i$ and $j(K_i)>u_j$.
For both $j$ and $h$ the first bundle is worth at most $X_j$.
Neither would envy $X_j$ at the original utilities since $j$ is
a source. Nobody X-envies $K_i$ by minimality. This contradicts
Pareto maximality.

With at least two sources, two or more envy edges would force
$i\to h\leftarrow j$. By reachability only $j$ could desire $K_i$ and
only $i$ could desire $K_j$, giving mutual demand.

\lead{Excluding an empty envy graph.}
If there is no envy, all three agents are sources. Draw $i\rightsquigarrow j$
when $i$ desires $K_j$. Every vertex has an incoming arrow. There are
no loops or pairs with mutual demand, so these arrows form a directed cycle.
Use indices $0,1,2$ modulo three with $i$ desiring $K_{i+1}$. Thus
\[
 i(L_{i+1})<i(g)<i(L_i).
\]
The disjoint bundles $C_i=U_{i+1}L_i$ improve everyone since
$i(C_i)>i(K_{i+1})$. Also $i(C_{i+1})<i(K_{i+2})\le u_i$.
If $i(L_{i-1})\le i(L_i)$ then $i(C_{i-1})\le u_i$. At least two
indices must fail this last test. With no failure the assignment works,
and with one failure at $i$ we can replace $C_{i-1}$ by $K_i$.
Its owner still improves and no agent X-envies it.

Relabel cyclically so $0,1$ fail. Thus $v_0(L_2)>v_0(L_0)$ and
$v_1(L_0)>v_1(L_1)>v_1(g)$. Give $U_2L_0$ to agent 1. It improves
on $K_2$ for 1. Agents 0 and 2 do not envy it since both prefer
$L_2$ to $L_0$ and neither values $X_2$ above her own original
bundle. For agent 2 this uses $v_2(L_0)<v_2(g)<v_2(L_2)$.

Apply the two-agent argument of Appendix~\ref{s:source} to $0,2$ with
bases $U_1,U_0$, additions $\{g\},L_2$ and agent 1's budget $u_1$.
Agent 1 values each of the four combinations at most $u_1$
since $v_1(L_2)<v_1(g)$ and she desires neither $K_1$ nor $K_0$.
Agent 0 desires $U_0L_2$ since $v_0(L_2)>v_0(L_0)$. This improves both
remaining agents outside $U_2L_0$, a contradiction.

\lead{The unique envy edge.}
Write the edge as $e\to t$, with $n$ the bystander. Set
\[
 E=UL,\qquad N=VH,\qquad T=X_t,\qquad K=U+g,\qquad F=V+g.
\]
Only $n$ can desire $K$ by reachability. Only $t$ can desire $F$, since
$e$ would give mutual demand with $n$. If there were two spares, take $K$
using the first and $F$ using the second. Then giving $T,K,F$ to
$e,n,t$ would improve all three while preserving EFX. Thus $g$ is unique.
Comparing the minimal desired bundles with $E,N$ gives
\begin{equation}\label{eq:basic}
       n(L)<n(g)<n(H),\qquad t(H)<t(g),\qquad e(L)>e(g).
\end{equation}
Indeed $n(K)>n(N)>n(E)$ and $n(F)<n(N)$ give the two inequalities
for $n$. Similarly $t(F)>t(T)>t(N)$ and $e(K)<e(E)$ give the other
two. Strict comparisons of distinct bundles use nondegeneracy.

\subsection{Replacing one good of the envied bundle}\label{s:replace}

\noindent Triples below are in order $e,n,t$. Let $\delta=e(T)-u_e>0$.
By \eqref{eq:basic}, $n(UH)>n(K)>u_n$ and $t(UH)<t(K)\le u_t$.
Thus $(T,UH,F)$ improves everyone unless $e$ holding $T$ X-envies
$UH$. Consequently
\begin{equation}\label{eq:heavy}
          \rho_e(UH)>e(T),\qquad e(H)>e(L)+\delta .
\end{equation}
Also $t(VL)\le u_t$, or $(T,K,VL)$ would improve everyone since
$n(L)<n(H)$ by \eqref{eq:basic} and $e(L)<e(H)$ by \eqref{eq:heavy}.
Thus $n,e$ both prefer $N$ to $VL$. Comparing $t(VL)$ with $t(F)>u_t$ gives
$t(L)<t(g)$ and hence $t(E)<t(K)$.

\lead{A comparison inside $T$.}
We claim that
\begin{equation}\label{eq:key}
   Y\subseteq T,\quad t(Y)>t(g)
   \quad\Longrightarrow\quad e(Y)>\delta+e(L).
\end{equation}
Put $X=T\setminus Y$. If $e(Y)\le\delta+e(L)$, then $e(Y)<e(H)$ by
\eqref{eq:heavy}, so
\[
\begin{aligned}
 e(XH)&>e(T), & e(VY)&<e(N)<u_e,\\
 t(XH)&<u_t, & t(VY)&>t(F)>u_t .
\end{aligned}
\]
Also $e(XH)-e(UY)=\delta+e(L)+e(H)-2e(Y)>0$.

If $n(Y)>n(H)$, give $XH$ to $e$. Both $n,t$ prefer $T$ to $XH$.
Use the two-agent argument in Appendix~\ref{s:source} with agents $n,t$,
bases $U,V$, additions $\{g\},Y$ and agent $e$'s budget $e(XH)$.
Only $n$ desires $K$, only $t$ desires $F$, and $n$ desires $VY$.
The preceding bounds put $K,F,UY,VY$ within the budget.
This improves all three.

Otherwise $n(VY)\le u_n$. Choose $B\subseteq XH$ minimal for being
desired by $e$ or $n$. If $e$ desires it, use $(B,K,VY)$, and if $n$
desires it, use $(E,B,VY)$. The other agent does not X-envy $B$
by minimality, and $t(XH)<u_t$. Neither $e$ nor $n$ envies $VY$,
and each old utility meets the EFX thresholds for $E,K$.
Both alternatives contradict Pareto maximality.
This proves \eqref{eq:key}.

\lead{The one-good replacement bound.}
If some $T-h+g$ is desired, it contains a minimal desired bundle
$X+g$ with $X\subsetneq T$, since no proper subset of $T$ is desired.
Put $Y=T\setminus X$. Agent $t$ cannot desire $X+g$, or replacing $T$
by it improves the assignment. Hence $t(Y)>t(g)$. By \eqref{eq:key},
$e(Y)>\delta+e(L)>\delta+e(g)$, so $e$ cannot desire $X+g$ either.

Thus $n$ desires $X+g$, implying $n(Y)<n(g)$ since $n(T)<u_n$.
Replacing $g$ by $H$ and using \eqref{eq:basic} gives
\[
           n(XH)>n(X+g)>u_n,\qquad t(XH)<t(X+g)\le u_t.
\]
Hence $(E,XH,F)$ improves $n,t$ unless $e$ X-envies $XH$.
So $e(XH)>u_e>e(N)$, giving $e(X)>e(V)$ and $e(VY)<e(T)$.

By \eqref{eq:heavy} take $B\subseteq UH$ minimal for $e(B)>e(T)$ or
$n(B)>u_n$. If $n(B)>u_n$, use $(T,B,F)$, since
$e(T)\ge\rho_e(B)$ by minimality and $t(UH)<u_t$.
Otherwise $e(B)>e(T)$ and $u_n\ge\rho_n(B)$. Use $(B,X+g,VY)$.
Here $t(VY)>t(F)>u_t$,
$n(VY)<u_n$ since $n(Y)<n(g)<n(H)$, and $e(VY)<e(T)$.
Thus $e$ prefers $B$ to $VY$ and $t(B)\le t(UH)<u_t$.
Neither X-envies $X+g$ by minimality. Each assignment improves everyone,
proving \eqref{eq:replace}.

\subsection{A cut for a specified agent}\label{s:cut}

\noindent To finish \eqref{eq:aux}, apply \eqref{eq:replace} for $t$.
Every $h\in T$ has $t(h)>t(g)$. Since $t(V+g)>t(T)$, this gives
$t(N)>t(V)>\rho_t(T)$. Applying \eqref{eq:key} to each singleton
$\{h\}\subseteq T$ gives $e(T-h)<e(U)$, whence $e(K)>\rho_e(T)$.

It remains to prove \eqref{eq:cut}. Write $R=EN+g$ and use
the two budgets $u_e,u_t$. Both $N$ and $K$ lie within both budgets.
In the remainder of this argument, desire is tested only for $e,t$.

\lead{An excluded pair.}
There are no disjoint $B,C\subseteq R$ with
\begin{equation}\label{eq:exclude}
 \begin{gathered}
 B\text{ a minimal desired bundle},\qquad
 n(C)\ge\max\{u_n,\rho_n(B)\},\\
 \rho_e(C)\le u_e,\qquad \rho_t(C)\le u_t.
 \end{gathered}
\end{equation}
Indeed, give $C$ to $n$, $B$ to an endpoint who desires it and
$T$ to the other endpoint. Both $e,t$ value $T$ at least at their
old utilities, which suffice for EFX toward $C,B$. Agent $n$ is
X-content with respect to $B$ by hypothesis and $T$ since
$n(T)<u_n$. This improves the recipient of $B$ without hurting anyone.

\lead{A two-budget EFX cut.}
Apply Lemma~\ref{lem:cut} with budgets $u_e,u_t$ and utility floor $u_n$.
Condition~\eqref{eq:exclude} excludes exactly the pair in
\eqref{eq:forbid}. The partition $N,E+g$ works since $N$ lies
within both budgets and $n(E+g)\ge n(K)>u_n$. Thus there is a
partition $P,Q$ of $R$ with both parts within both budgets and
worth at least $u_n$ to $n$, who is X-content with either part
relative to the other.

\lead{Choosing $Z$.}
For the prescribed $j\in\{e,t\}$, maximize $j(Z)$ over sets $Z$
within both budgets such that
\[
  Y=R\setminus Z,\qquad n(Z)\ge u_n,\qquad
  n(Y)\ge\max\{u_n,\rho_n(Z)\}.
\]
Both $N,K$ are feasible, as they are disjoint and $n(K)>n(N)=u_n\ge\rho_n(K)$.
Thus $j(Z)>\rho_j(T)$ by \eqref{eq:aux}. For $j=t$ this also gives
$t(Z)\ge t(N)$ and $t(Z)\ge t(K)>t(E)$. Both parts of the two-budget
EFX cut are also feasible, so $j(Z)\ge\max\{j(P),j(Q)\}$. Their $j$-values are distinct, so
$j(Z)>j(R)/2$, or $j(Z)>j(Y)$.

\lead{Why $n(Z)\ge\rho_n^2(Y)$.}
Suppose otherwise. Then $Y$ contains at least two goods. Let $Y-y$
be the min-good deletion of $Y$ for $n$. Then
\[
      n(Y)-2n(y)\ge\rho_n^2(Y)>n(Z),\qquad n(Y-y)>n(Z+y).
\]
Thus $Z+y$ still satisfies the two constraints for $n$. Since
$j(Z+y)>j(Z)$, it exceeds a budget and contains a minimal desired
bundle $B$. Now $n(Y-y)\ge\max\{u_n,\rho_n(B)\}$.
By \eqref{eq:exclude} with $C=Y-y$ there is a minimal desired
bundle $G\subsetneq Y-y$. Applying the same exclusion to $G$
with $C=Z$ gives $\rho_n(G)>n(Z)\ge u_n$. The more valuable of
$B,G$ to $n$ can therefore serve as $C$ against the other. It meets
the utility floor and the EFX threshold for the other, and each of its
proper subsets lies within both budgets.
This contradiction proves the bound.

Finally a minimal desired bundle $B\subsetneq Y$ would satisfy
$\rho_n(B)\le\rho_n^2(Y)\le n(Z)$, impossible with $C=Z$ in
\eqref{eq:exclude}. Thus every proper subset of $Y$ lies within both budgets. This is
the last requirement of \eqref{eq:cut} and proves the three-agent lemma. \done

\section{Proof of the three-agent threshold lemma}\label{app:sat}
As in Section~\ref{sec:complete}, assume that the inclusion-maximal
offer $S$ has no $K_4$-certificate. Write $H$ for the minimal non-offer
in Lemma~\ref{sat} and set
\[
             t_k=\rho_k(H),\qquad G=M\setminus(HS).
\]
Thus $t_k$ is the utility that makes $k$ X-content with respect
to $H$. A spare here means a good of $G$ left unassigned. When we
replace $H$ by another non-offer we specify the change.
Agent names in this appendix are local and need not agree with
the vertices of the prescribed cycle.

\subsection{When only one agent meets the threshold at \texorpdfstring{$S$}{S}}\label{local}
The following proposition isolates the principal difficulty.

\begin{proposition}\label{prop:local} Suppose the offering agents $a,b,d$ satisfy
\begin{equation}\label{sat:1}
       a(S)<t_a,\qquad b(S)<t_b,\qquad d(S)>t_d.
\end{equation}
Neither of the following can exist.
\begin{itemize}\tightlist
\item \emph{Two-owner configuration.} Agents $a,b$ hold disjoint
bundles in $G$. They are mutually EFX, neither X-envies $H$, and
at least one spare remains.
\item \emph{Three-owner configuration.} One of $a,b$ holds $H$,
the other holds $W\subseteq G$, and $d$ holds $D\subseteq G$ with
$d(D)>d(S)$. The three holdings form a witness for $S$ and at
least one spare remains.
\end{itemize}
\end{proposition}
In the first configuration $H$ is unassigned. In the second, one
of $a,b$ holds $H$ and $d$ also has a bundle. Under \eqref{sat:1} an owner in the first configuration
strictly prefers her holding to $S$, since its value is at least
her threshold for $H$.

We prove Proposition~\ref{prop:local} in \sect{sharedold} through
\sect{localend}. First we turn any two-owner configuration into a
three-owner configuration. Then we maximize $d$'s utility over the
latter, allowing $H$ to change owners. We distinguish whether one or
both of $a,b$ can meet their threshold for $H$ with a proper subset
of the remaining goods. In either case an exchange contradicts
maximality or yields a $K_4$-certificate. Finally, \sect{satproof}
uses the proposition to handle all threshold orderings.

We repeatedly use the fact that an agent cutting a set into two
parts to maximize the lesser value is X-content with either part
relative to the other, by the transfer argument of Lemma~\ref{extend}.
We also use the identity
\[
 \rho_k(B+x)=\max\{k(B),\rho_k(B)+k(x)\}\qquad (B\ne\varnothing).
\]

\subsection{Alternative owners of the same bundle}\label{sharedold}
Sections~\ref{sharedold}--\ref{switch} do not require \eqref{sat:1}.
The bounds preceding the construction of a $K_4$-certificate apply
to any non-offer $H$, even if it has a non-offer deletion.

Use temporary labels $u,i,j$ for the offering agents. Let $M=S H V P L$
with $L\ne\varnothing$ and $H$ a non-offer. Suppose $u(P)>u(S)$
and $i,j$ are alternative owners of $V$ relative to $H$ with $u$
holding $P$. Thus $u(P)\ge\max\{\rho_u(H),\rho_u(V)\}$ and
$k(V)\ge\max\{\rho_k(H),\rho_k(P)\}$ for $k=i,j$. Put
$q_k=\max\{\rho_k(H),\rho_k(V)\}$ for all three agents.

For $x\in L$, write $T=S+x$, $B=P(L-x)$. We claim
\begin{equation}\label{sat:2}
  k(B)<q_k\ (k=i,j), \qquad u(B)<\rho_u(T).
\end{equation}
If either of the first two bounds fails, set
$s_k=\max\{q_k,\rho_k(P)\}$ for $k=i,j$. Since $P\subseteq B$,
$B$ reaches at least one of these thresholds. Choose $E\subseteq B$
inclusion-minimal for reaching either threshold. Let $i$ be an agent whose threshold is reached.
Let $Q$ be $u$'s preferred bundle among $P,E$. Apply the three-trial
offer lemma (Lemma~\ref{lem:vac}) outside $H\cup T$.
\[
 \renewcommand{\arraystretch}{1.4}
 \begin{array}{c|ccc}
       & f_u&f_i&f_j\\ \hline
  u &\vac{u(Q)}& Q&Q\\
  i & E&\vac{s_i}& V\\
  j & V&V&\vac{s_j}
 \end{array}
\]
Both alternative owners of $V$ are X-content with respect to
$E$ by minimality and $P$ by hypothesis. The boxed values $s_i,s_j$
meet the EFX thresholds for $H,V,Q$, and $u(Q)$ meets those for
$H,V,E$. Each $k$ given $V$ obtains at least $s_k$. The two bundles
in each column are disjoint. Since $T=S+x$ is a non-offer,
Lemma~\ref{lem:vac} would make $H$ an offer.

Now assign $B$ to $u$ and $V$ to either $i$ or $j$. By the first
two bounds the agents are mutually EFX and neither X-envies $H$.
If $u(B)\ge\rho_u(T)$, either recipient of $V$ must X-envy $T$
by displacement. Take a subset of $T$ minimal for reaching $i(V)$
or $j(V)$. Give it to an agent whose threshold it reaches and $V$
to the other, leaving $B$ with $u$. This witnesses $H$, proving
\eqref{sat:2}. Two spares are impossible. We could choose $x$ cheaper
to $u$ than another spare $y$ and get $u(B)\ge u(P+y)>u(S+x)$.
Thus $B=P$.

Finally $k(S)<q_k$ for $k=i,j$. Otherwise take a subset of $S$
minimal for reaching either bound and repeat the last assignment
with $P$ given to $u$.

\begin{lemma}[The other owner's threshold]\label{lem:other}
For the alternative owners above, let $I$ be a min-good deletion of
$V$ for $i$. If $i(I)=\rho_i(V)>t_i$, then
\[
           \max\{j(P),j(I),j(S)\}<t_j .
\]
\end{lemma}
\begin{proof}
We have $i(I)=q_i>\max\{i(P),i(S)\}$. If
$j(I)\ge\max\{t_j,\rho_j(P)\}$, agents $i,j$ would be alternative
owners of $I$ with $u$ holding $P$, leaving two spares.
Hence $j(I)<\max\{t_j,\rho_j(P)\}$.
Suppose $j(P)\ge t_j$. Then $j(P)>j(I)$, and the following diagram
is available outside $H\cup(S+x)$.
\[
\renewcommand{\arraystretch}{1.4}
\begin{array}{c|ccc}
 &f_i&f_j&f_u\\\hline
 i&\vac{i(I)}&I&I\\
 j&V&\vac{j(P)}&P\\
 u&P&P&\vac{u(P)}
\end{array}
\]
The first boxed value meets the EFX thresholds for $V,P,H$,
and the second and third meet those for $I,P,H$. For $u$ use
$I\subset V$. Each assigned agent reaches her threshold, in
particular $j(V)\ge q_j>j(P)$. The two assigned agents in each
trial are mutually EFX. Lemma~\ref{lem:vac} would make $H$ an
offer. Thus $j(P),j(I)<t_j$. If $j(S)\ge t_j$, giving $I,S,P$
to $i,j,u$, respectively, witnesses $H$, also impossible.
\end{proof}

\subsection{Moving the last good}\label{move}
Take $M=S H V P+\!x$ and $q_k=\max\{\rho_k(H),\rho_k(V)\}$ for all three offering agents. Write $Z=P+x$ and $R=SZ$. Use either of the following settings.
\begin{enumerate}
\setlength{\itemsep}{1pt}
\item \emph{Common reference.} In the setting of \sect{sharedold}
both agents $k=i,j$ use the reference bundle $C_k=V$ and budget
$r_k=q_k$.
\item \emph{Two non-offers.} Both $H,V$ are non-offers. Agent $u$
holding $P$ is X-content with respect to both and prefers $P$ to
$S$. For each $k=i,j$ choose a reference bundle $C_k\in\{H,V\}$ with
$r_k=k(C_k)\ge q_k$ and $r_k>\max\{k(P),k(S)\}$. The reference bundles
may coincide. An agent may prefer the other bundle to her reference bundle.
\end{enumerate}
In either case, for each $C_k$, the other member of $\{H,V\}$ is a
non-offer. In the displacement arguments below we assign only one reference bundle
at a time. In both cases
\[
      k(C_k)\ge r_k\ge q_k,\qquad r_k>\max\{k(P),k(S)\}.
\]
An agent given her reference bundle is therefore X-content with respect
to both $H,V$ and any bundle within her budget.

In the second case we also have $u(P)<\rho_u(S+x)$. Otherwise
each $k$ given $C_k$ must X-envy $S+x$ by displacement with the
other member of $\{H,V\}$ left unassigned. Take a subset of $S+x$
minimal for reaching $i(C_i)$ or $j(C_j)$. Give it to an agent
whose threshold it reaches and the other agent her reference bundle, with
$u$ retaining $P$. This witnesses the remaining non-offer.

Apply Lemma~\ref{lem:cut} to $R$ with budgets $r_i,r_j$ and utility floor
$u(P)$. No subset of $R$ ties either budget, since the positive
budget is attained on a subset of $HV$. The partition $P,S+x$
is feasible since $P$ lies within both budgets and $u(S+x)>u(P)$. To exclude \eqref{eq:forbid}, give $J$ to an agent
whose budget it exceeds, the other agent her reference bundle, and $C$
to $u$. All three are X-content with respect to $H,V$.
The inequalities for deletions of $C$ give the comparisons toward
$C$. The agent holding her reference bundle does not X-envy $J$ by
minimality, and $u(C)\ge\rho_u(J)$ by hypothesis. This witnesses
the unassigned member of $\{H,V\}$, a contradiction. Both parts
of the resulting cut lie within both budgets, giving
\begin{equation}\label{sat:3}
                   k(R)<2r_k\qquad(k=i,j).
\end{equation}

\lab{Certifying the deletions of $Z$.}
If $k(C_k)\ge\rho_k(Z)$ for $k=i,j$, then $\Di(Z)\subseteq\F$.
Suppose instead $F=Z-f$ is a non-offer. Each $k$ given $C_k$ is
X-content with respect to $F$ and the other member of $\{H,V\}$.
Thus each must X-envy $S+f$ by displacement. Choose a minimal
desired bundle in $S+f$ for thresholds $i(C_i),j(C_j)$. Give it
to an agent desiring it, and give the other agent her reference bundle.
Minimality and the reference bounds make them mutually EFX.
Neither X-envies $F$ or the remaining member of $\{H,V\}$,
contradicting displacement. Here the comparisons with $Z$ use the
actual reference values, which can exceed the budgets.

\subsubsection*{When a proper subset of $Z$ exceeds a budget}
Suppose $E\subsetneq Z$ is inclusion-minimal for $k(E)>r_k$.
Let $\ell$ be the other agent among $i,j$ and put $N=R\setminus E$.
Then $N$ strictly contains $S$, so it is a non-offer, and
$k(N)<r_k$ by \eqref{sat:3}. If a deletion of $E$ exceeds $r_\ell$
for $\ell$, then $\ell(N)<r_\ell$. Give that deletion to $\ell$
and $C_k$ to $k$. Displacement is impossible since $N$ and the
unassigned member of $\{H,V\}$ are both non-offers. Thus
$\ell(C_\ell)\ge\rho_\ell(E)$. With $E$ given to $k$, agent
$\ell$ holding $C_\ell$ must X-envy $N$, again by displacement.
Hence $\ell(E)<r_\ell$ by \eqref{sat:3}.

If $u(E)\ge q_u$, choose a minimal desired bundle $J\subseteq N$
for thresholds $r_\ell,u(E)$. Such a bundle exists since
$\rho_\ell(N)>\ell(C_\ell)\ge r_\ell$. In the order $(k,\ell,u)$
assign $(C_k,J,E)$ if $\ell$ desires $J$, and $(E,C_\ell,J)$ if
$u$ desires it. Each assignment witnesses the unassigned non-offer.
In the first, $k(C_k)\ge\rho_k(E)$ by minimality. In the second,
$k(E)>k(N)\ge k(J)$. In both, the agent receiving $J$ or $E$
other than $u$ meets the EFX thresholds for $H,V$. The remaining
comparisons use $\ell(E)<r_\ell$ and minimality of $J$. Thus
$u(E)<q_u$. If $u(S)\ge q_u$, assigning $(E,C_\ell,S)$ gives
the same contradiction.

\subsection{Consequences of the two budget bounds}\label{switch}
Continue with $E,N$ from \sect{move}. Suppose $A\in\{H,V\}$,
the other bundle is a non-offer, and $u(A)>q_u$. Take a minimal
desired bundle $J\subseteq N$ for thresholds $r_\ell,u(A)$.
Assign $(E,J,A)$ if $\ell$ desires $J$ and $(E,C_\ell,J)$ if $u$
does, again in the order $(k,\ell,u)$. Either choice witnesses a
non-offer. When both $H,V$ are non-offers, taking $A$ with
$\rho_u(A)=q_u$ gives this contradiction since $u(A)>\rho_u(A)$.
Thus no proper subset of $Z$ can exceed either budget in that case.
With a common reference, the existence of $E$ implies
$u(V)\le q_u$, forcing $q_u=t_u$ and hence $u(V),u(S)<t_u$.

In all cases $\Di(V)\subseteq\F$ by Corollary~\ref{cor:spare}.
Indeed a non-offer deletion $V-f$ alongside $H$ with $u$ holding
$P$ would leave two spares $f,x$. With a common reference and
$u(S)>t_u$, we have $\rho_k(Z)\le q_k$ for $k=i,j$, since any
offending deletion would contain a minimal subset $E$ as above.
With two non-offers we have $\rho_k(Z)\le r_k$ unconditionally.
In either situation $k(C_k)\ge\rho_k(Z)$ for both agents, so the
test in \sect{move} certifies $\Di(Z)$. We use the following
consequences.
\begin{itemize}\tightlist
\item With two non-offers and distinct reference bundles, if
$\Di(H)\subseteq\F$, assigning $C_i,C_j,Z$ to $i,j,u$ respectively
gives a $K_4$-certificate.
\item With a common reference and $u(S)>t_u$, we have
$\rho_k(Z)\le q_k$ for $k=i,j$. If also $\Di(H)\subseteq\F$ and
either agent $k$ has $k(H)\ge\rho_k(V)$, give her $H$, the other
agent $V$, and $Z$ to $u$. This gives a $K_4$-certificate since both
of the first two agents reach their budgets.
\end{itemize}

\subsubsection*{A useful fact about two non-offers}
Let $H,N$ be non-offers and $M=S H N P+f$, where $u$ holding $P$
is X-content with respect to both and $u(P)>u(S)$. Displacement
forces $u(P)<\rho_u(S+f)$ since $S+f$ is a non-offer. For either
other agent $k$ and $A\in\{H,N\}$,
\begin{equation}\label{sat:4}
 k(A)\ge\max\{t_k,\rho_k(N)\},\quad k(A)>k(S)
 \quad\Longrightarrow\quad k(A)>k(P).
\end{equation}
If $k(P)>k(A)$ and $k(P)>k(S+f)$, assign $P$ to $k$ and $S+f$
to $u$. Otherwise, if $k(S+f)>k(P)>k(A)$, let $u$ cut $P(S+f)$
maximizing the lesser value and let $k$ choose. Agent $u$ keeps at
least $u(P)$ and is X-content with respect to the other part by
the transfer argument. Agent $k$ gets more than $k(P)$ by averaging.
Either way displacement with $H,N$ is impossible.

If $k(S)\ge\max\{t_k,\rho_k(N)\}$, the same two arguments exclude
$k(P)>k(S)$. The reverse order is impossible by assigning $S$ to
$k$ and $P$ to $u$. Thus \emph{either other agent given $S$ must
X-envy at least one of $H,N$}.

\subsection{Restrictions on a pair with one agent absent}\label{pair}
Temporarily assume only $d(S)>t_d$ and that $H$ is a minimal
non-offer. Give the other two agents disjoint bundles outside $HS$
with a spare remaining. Assume they are mutually EFX, neither
X-envies $H$, and each prefers her holding to $S$. This includes
every two-owner configuration under \eqref{sat:1}.

Let $V$ be the bundle preferred by $d$, with owner $j$. Call the
other bundle $P$, with owner $u$. We have $d(V)>d(S)$, since
otherwise giving $S$ to $d$ alongside the two existing holdings
witnesses $H$. Thus $j,d$ are alternative owners of $V$ with $u$
holding $P$. There is just one spare $x$. Write $Z=P+x$.
The results in \sect{sharedold} through \sect{switch} give
\begin{equation}\label{sat:5}
 \begin{aligned}
 q_d=\rho_d(V)&>\max\{d(S),d(P)\},\\
 q_j=t_j&>\max\{j(S),j(P),\rho_j(V)\},\\
 \Di(V)&\subseteq\F .
 \end{aligned}
\end{equation}
For the second line, if $\rho_j(V)\ge t_j$, a min-good deletion of $V$ for $j$ attains $q_j>j(P),j(S)$ and can replace $V$. The resulting pair still meets all the starting conditions and leaves two spares, contradicting the one-spare conclusion just proved.

Consider the assignment
\begin{equation}\label{sat:6}
 \begin{array}{c|ccc}
 \text{Agent}&u&d&j\\\hline
 \text{Bundle}&Z&V&H
 \end{array}
\end{equation}
Of the witness comparisons, only those from $d$ or $j$ toward $Z$
can fail. Indeed $u$ improves, $d$ gets her preferred bundle of
$P,V$, and $j(H)>t_j>\max\{\rho_j(V),j(S)\}$. If no proper subset
of $Z$ exceeds either budget, then $\rho_k(Z)\le q_k$ for $k=d,j$.
Both comparisons hold and $k(V)\ge\rho_k(Z)$ for both agents.
Hence $\Di(Z)\subseteq\F$ by \sect{move}. Together with the
deletions of $H,V$ this gives a $K_4$-certificate. Thus a proper
subset of $Z$ exceeds a budget, and \sect{switch} gives
\begin{equation}\label{sat:7}
                       u(S),u(V)<t_u .
\end{equation}
This argument did not assume either original owner's inequality
in \eqref{sat:1}. Thus the existence of the pair forces both
inequalities under our contradiction hypothesis.

\subsubsection*{Comparing the two maxima}
Now assume \eqref{sat:1}. Put $\beta=\max d(V)$ over two-owner
configurations, with $\beta=d(S)$ if there are none. Each two-owner configuration gives
a three-owner configuration by assigning $H$ to $j$, $P$ to $u$,
and $V$ to $d$. Indeed $j(H)>t_j>\max\{j(P),j(S),\rho_j(V)\}$.
Agents $u,d$ are mutually EFX, neither X-envies $H$, and both
prefer their holdings to $S$.

Suppose either configuration in Proposition~\ref{prop:local} exists.
Then a three-owner configuration exists. Let $\lambda$ be the maximum
of $d(D)$ over all such configurations. We have $\lambda\ge\beta$
and $\lambda>d(S)$. We consider $\lambda=\beta$ and $\lambda>\beta$
separately before combining the arguments.

\subsection{Maximizing the utility of \texorpdfstring{$d$}{d}}\label{maxstate}
The goal in \sect{maxstate} through \sect{third} is to obtain $G=D\sqcup C$ with $d(D)=\lambda$, $d(D)\ge\rho_d(C)$ and $\Di(D)\subseteq\F$. We will be able to assign $H$ to $i$ and a proper subset of $C$ to $j$, where $\{i,j\}=\{a,b\}$.

\subsubsection*{When $\lambda=\beta$}
Choose a two-owner configuration attaining $\beta$ as in \sect{pair}.
We claim $d(V)\ge\rho_d(Z)$. Otherwise choose $Y=Z-p$ with $d(Y)>d(V)$.
Then $j(Y)<t_j$. Indeed if $j(Y)\ge t_j$, the bounds \eqref{sat:3} imply
\[
                 j(S+p)<t_j,\qquad d(S+p)<q_d.
\]
Cut $VY$ maximizing the lesser $d$-value and let $j$ choose. The
partition $V,Y$ guarantees $d$ at least $d(V)>q_d$. The two parts
together are worth at least $2t_j$ to $j$. Thus the agents are
mutually EFX and neither X-envies $H$ or $S+p$, contradicting
displacement. Also $u(Y)<t_u$, since otherwise assigning $Y$ to $u$
and $V$ to $j$ would exceed $\beta$. Indeed $j(Y)<t_j$ and
$u(Y)\ge t_u>u(V)$ by \eqref{sat:7}. But now giving $H,V,Y$
to $u,j,d$, respectively, yields a three-owner configuration above
$\lambda$ with spare $p$.

So take $D=V,C=Z$. We have $\rho_k(D)<t_k$ for $k=a,b$
by \eqref{sat:5}, \eqref{sat:7}. Both agents can reach their
thresholds on proper subsets of $C$. Agent $u$ does so with $P$.
If no such subset reaches $t_j$ for $j$, then $\rho_j(C)<t_j$.
Thus $j$ is X-content with respect to $C$ whether given $H$ or
$V$, as is $d$ given $V$. The reference test in \sect{move}
certifies $\Di(C)$ and \eqref{sat:6} gives a $K_4$-certificate.
Hence $\rho_j(C)\ge t_j$. We can now pass to \sect{both}.

\subsubsection*{When $\lambda>\beta$}
Until \sect{both}, consider three-owner configurations in which
$i$ holds $H$, $j$ holds $W$ and $d$ holds $D$ with $d(D)>\beta$.
In every such configuration
\begin{equation}\label{sat:8}
                        i(D),i(W)<t_i.
\end{equation}
If $i(D)\ge t_i$, then $i(D)<\rho_i(W)$, since otherwise giving
$D$ to $i$ and $W$ to $j$ yields a two-owner configuration exceeding
$\beta$. Thus $i(W)>i(D)$ in that case. Whenever $i(W)\ge t_i$,
we therefore have $i(W)\ge\rho_i(D)$. Hence $i,j$ are alternative
owners of $W$ with $d$ holding $D$. Since $i$ can take $H$ and
$d(S)>t_d$, the common-reference case of \sect{switch} gives a
$K_4$-certificate. This proves \eqref{sat:8}.

\subsection{Forcing a single spare}\label{onespare}
Continue with $\lambda>\beta$. Choose a three-owner configuration
maximizing $d(D)$. First we prove facts true for every maximizer,
before resolving ties. Test desire at the current utilities
\begin{equation}\label{sat:9}
                   i(H),\quad j(W),\quad d(D).
\end{equation}
Thus, by Section~\ref{sec:diag}, no agent at her current utility
X-envies a minimal desired bundle.

\lab{For every spare $g$, some proper subset of $D+g$ is desired.}
Otherwise assigning $g$ to $d$ preserves the witness and $g$ is the
least valuable good of $D+g$ for $d$. A further spare would contradict
maximality. With only $g$ unassigned, the enlarged witness cannot
have all deletions in $\F$, since it would give a $K_4$-certificate.

All deletions of the old bundles $W,D$ are offers. Indeed, a
non-offer deletion of either would leave two spares, the deleted
good and $g$, alongside $H$ and the unchanged owner. That owner
prefers her holding to $S$ by \eqref{sat:1} or the definition of
the three-owner configuration. This contradicts
Corollary~\ref{cor:spare}.

Hence $N=D+g-f$ is a non-offer for some $f$. Apply \sect{switch}
with $j$ holding $W$. Since $d(S)>t_d$, agent $d$ given $S$
must X-envy $N$, so $\rho_d(N)>d(S)$. Agent $d$ can use $N$
as a reference bundle since $d(N)>\rho_d(N)>d(S)>t_d$. Agent $i$ can use
$H$ since the addition preserved EFX. Both reference bundles are
preferred to $S,W$ by their respective agents by \eqref{sat:4}.
The case of two non-offers in \sect{switch} gives a $K_4$-certificate,
a contradiction.

\lab{Furthermore $d(W)<d(D)$.}
Take a minimal desired bundle $R\subsetneq D+g$. Agent $d$ cannot
desire it, since replacing $D$ by $R$ leaves at least one spare.
If $i$ desires $R$, giving $R$ to $i$ and $W$ to $j$ yields a
two-owner configuration, so $d(W)\le\beta$. If $j$ desires $R$
and $d(W)>d(D)$, give $R$ to $j$ and $W$ to $d$. They are mutually
EFX by minimality of $R$ and because $j$ prefers $R$ to $W$.
Again the unused part of $D+g$ provides a spare.

\subsubsection*{Resolving ties}
Among maximizers minimize $d(g)$ over all choices of a spare $g$,
then maximize $j(W)$ with the agent labels and $g$ fixed. We claim
$g$ is the only spare. Otherwise let $h$ be a second spare. Only
$j$ can desire a minimal desired bundle $R\subsetneq D+g$, since
if $i$ desired $R$ we would obtain a two-owner configuration with
two spares. Adding $h$ directly to $W$ would contradict the last
maximization if EFX were preserved. Thus there is also a minimal
desired bundle $F\subsetneq W+h$. Agent $j$ cannot desire $F$,
again by the last maximization. Give $R$ to $j$ and $F$ to an
agent desiring it. Minimality guarantees the EFX comparisons toward
both bundles at the old utilities. Each assignment leaves an unused
good in the corresponding enlarged bundle. If $i$ takes $F$ we get
a two-owner configuration with two spares. If $d$ takes it we improve
on $\lambda$ while $i$ keeps $H$.

\subsection{EFX toward the remaining goods}\label{third}
Put $C=W+g$. To prove $d(D)\ge\rho_d(C)$, we allow $H$ to change owners.

\lab{Changing the owner of $H$.}
Suppose $F\subsetneq C$ satisfies $i(F)\ge t_i$ and each utility in
\eqref{sat:9} meets its agent's EFX threshold for $F$.
If $j(F)\ge\max\{t_j,\rho_j(D)\}$, giving $F$ to $j$ while $i,d$
keep their holdings contradicts \eqref{sat:8}. If this test fails,
$j(D)\ge t_j$ would imply $j(D)>j(F)$. Giving $F$ to $i$ and $D$
to $j$ would then exceed $\beta$ by \eqref{sat:8}. Thus
$j(F),j(D)<t_j$. We can give $H$ to $j$ and $F$ to $i$, leaving
$D$ with $d$. In particular $d(F)<d(D)$ by \sect{onespare}.

Suppose $X\subsetneq C$ has $d(X)>d(D)$. Since $d(X)>d(W)$,
we have $g\in X$ and every good in $C\setminus X$ is cheaper than
$g$ to $d$. Choose a minimal desired bundle $F\subseteq X$. If $j$
desires $F$, replace $W$ by $F$. If $i$ desires it, change the owner
of $H$ as above. Either assignment leaves a cheaper spare, so only
$d$ desires $F$.

Take a minimal desired bundle $R\subsetneq D+g$ as in \sect{onespare}.
If $i$ desires $R$, giving $R$ to $i$ and $W$ to $j$ yields a
two-owner configuration. It has just one spare and $i(D)<t_i$, so
$R=D-y+g$ and $d(y)>d(g)$ by $d(R)\le\beta$. Also $i(g)>i(y)$
by \eqref{sat:8}, and $j(R)<t_j$ by \eqref{sat:5}, \eqref{sat:7}
in \sect{pair}. If $d$ prefers $R$, use \eqref{sat:7} for $j$.
If $d$ prefers $W$, use \eqref{sat:5} for $j$.

Set $Y=F-g+y$, so $d(Y)>d(F)>d(D)$. Suppose $i(R)\ge\rho_i(Y)$.
If $j(Y)\ge t_j$, giving $R$ to $i$ and $Y$ to $j$ yields a
two-owner configuration above $\beta$. If $j(Y)<t_j$, assigning
$H,R,Y$ to $j,i,d$ respectively improves $d$ since $d(Y)>d(R)$
and $j(R)<t_j$. Finally, if $i$ holding $R$ X-envies $Y$, we have
$i(F)>i(Y)>i(R)>i(H)$, contrary to $d$ alone desiring $F$.

\subsubsection*{Exchanging goods between $j$ and $d$}
Thus $j$ desires $R$. If $j(D)>j(W)$, give $D$ to $j$ and $F$
to $d$. This improves on $\lambda$ and leaves a spare in $C\setminus F$.
Otherwise $R$ must contain $g$ since $j$ does not desire
$D$, and $F$ contains $g$ since $d(W)<d(D)$. Write $D=AT,W=BL'$
with $R=A+g,F=B+g$. Then
\[
       j(L')>j(g)>j(T),\qquad d(T)>d(g)>d(L').
\]
If $i(L')<i(T)$, give $AL'$ to $j$ and $F$ to $d$. Otherwise
give $R$ to $j$ and $BT$ to $d$. The inequalities $j(L')>j(g)$
and $d(L')<d(T)$ ensure that $AL'$ improves $j$ and is worth less
than $D$ to $i,d$ in the first case. In the second, $d(T)>d(g)$
and $j(T)<j(L')$ ensure that $BT$ improves $d$ and is worth less
than $W$ to $i,j$. Minimality guarantees EFX toward $F$ in the
first case and $R$ in the second. The unused set is $T$ or $L'$,
respectively. Both are nonempty since the desired bundles are
proper subsets. We improve $d$ while keeping a spare, a contradiction.
Thus $d(D)\ge\rho_d(C)$.

\lab{One last observation.}
If $\rho_i(C)\ge t_i$, choose a minimal $U\subsetneq C$ with
$i(U)\ge t_i$. Suppose $j(D)\ge t_j$. If $j(D)\ge\rho_j(U)$,
giving $U$ to $i$ and $D$ to $j$ exceeds $\beta$ by \eqref{sat:8}.
If $j(D)<\rho_j(U)$, assign $H,U,D$ to $i,j,d$ respectively.
This contradicts \eqref{sat:8} by minimality and $d(D)\ge\rho_d(C)$.
Hence $j(D)<t_j$ in this situation.

\subsection{Both agents can meet their thresholds with a deletion of \texorpdfstring{$C$}{C}}\label{both}
Return to both possibilities for $\lambda$. Suppose first that
$\rho_a(C)\ge t_a$ and $\rho_b(C)\ge t_b$. Equivalently, each agent
can be X-content with respect to $H$ given some proper subset
of $C$. We have
\begin{equation}\label{sat:10}
 \begin{gathered}
 d(D)=\lambda\ge\rho_d(C),\qquad \Di(D)\subseteq\F,\\
 \rho_k(D)<t_k\quad(k=a,b).
 \end{gathered}
\end{equation}
For $\lambda=\beta$ this is \sect{maxstate}. For $\lambda>\beta$, use \sect{onespare} through \sect{third} and \eqref{sat:8}. In this latter case we even know $k(D)<t_k$ for both agents.

\subsubsection*{No proper subset of $C$ meets both thresholds}
Suppose $V\subsetneq C$ satisfies $a(V)\ge t_a$ and $b(V)\ge t_b$.
Choose $V$ inclusion-minimal for these two inequalities. Then $a,b$
are alternative owners of $V$ with $d$ holding $D$.
By \eqref{sat:10} and \sect{sharedold} through \sect{switch}, only
one good $z$ lies outside $V$ in $C$, and
\[
 \rho_k(D+z)\le\max\{t_k,\rho_k(V)\}\qquad(k=a,b).
\]
Both agents would X-envy $V$ if given $H$, since otherwise the
common-reference case gives a $K_4$-certificate. Let $L_k$ be a
min-good deletion of $V$ for $k$. For $\{k,\ell\}=\{a,b\}$,
\[
              k(L_k)>k(H),\qquad \ell(L_k)<t_\ell
\]
by minimality. In particular $k(L_k)\ge\rho_k(D+z)$.

If $\ell$ holding $H$ X-envies $D+z$, take a deletion $Y$
with $\ell(Y)>\ell(H)$. Giving $Y$ to $\ell$ and $L_k$ to $k$
yields a two-owner configuration with two spares, impossible by
\sect{pair}. Thus $k(H)\ge\rho_k(D+z)$ for $k=a,b$.
Give $D+z$ to $d$, $L_a$ to $a$, and $H$ to $b$. This yields a
three-owner configuration with the good deleted from $V$ as a
spare, improving on $\lambda$. The comparison from $d$ toward
$L_a$ follows from $L_a\subset V\subseteq C$ and $d(D)\ge\rho_d(C)$.

\subsubsection*{The two min-good deletions are different}
Let $p_k$ be the least valuable good of $C$ to $k$, and put
$W_k=C-p_k$. For either order $k,\ell$ of $a,b$ the preceding
conclusion gives
\begin{equation}\label{sat:11}
 k(W_k)\ge t_k>k(W_\ell),\qquad k(p_\ell)>k(p_k).
\end{equation}
Assigning $W_k,H,D$ to $k,\ell,d$, respectively, maximizes
$d$'s utility for either choice of $k$. Indeed
$k(W_k)\ge\rho_k(D)$ by \eqref{sat:10}, $\ell(H)>\ell(W_k)$ by
\eqref{sat:11}, and $d(D)\ge\rho_d(W_k)$ by \eqref{sat:10}.
The sole spare is $p_k$.

\subsection{Two decreasing arguments}\label{decrease}
\lab{First argument.}
Write $r=\rho_d(S)$. We claim $d(p_k)>\lambda-r$ for at least
one agent $k$. Otherwise $d(D)\ge\rho_d(S+p_k)$ for both choices,
since $d(D)>d(S)$. Give $W_k$ to $k$ and $D$ to $d$. Displacement
with $H,S+p_k$ forces $k(W_k)<\rho_k(S+p_k)$.

Start with $J=S$. Give $W_k$ to $k$, $D$ to $d$, and $J+p_k$ to
$\ell$. Maintain $\ell(J+p_k)\ge t_\ell$, which holds initially
by the last strict inequality for $\ell$ and \eqref{sat:11}. This
ensures EFX for $\ell$ toward $H,W_k,D$. Agent $d$ is X-content
with respect to all three relevant bundles since $J\subseteq S$.
Only $k$ can X-envy another bundle, namely $J+p_k$.

If so, the offending deletion removes some $s\in J$ since
$k(S)<t_k$. Exchange the roles of $k,\ell$ and replace $J$ by $J-s$.
The bundle now given to $k$ satisfies
\[
                k(J-s+p_\ell)> k(J-s+p_k)>k(W_k)\ge t_k.
\]
Thus the invariant persists. Termination witnesses $H$, impossible.

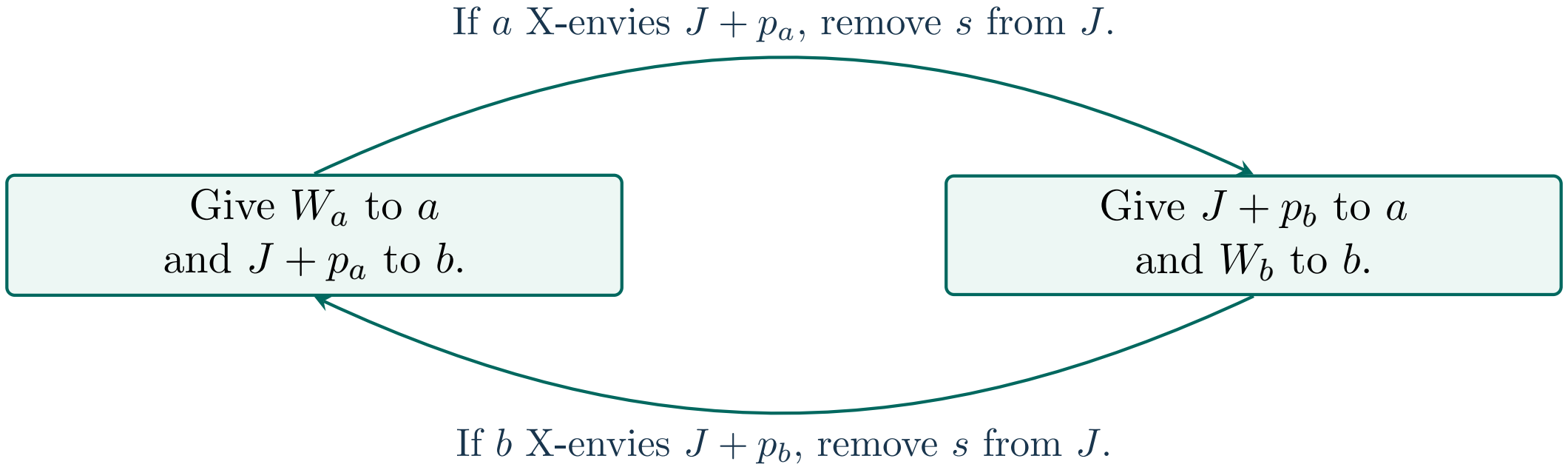
\begin{center}
\begin{tikzpicture}
\node[result,minimum width=55mm,align=center] (k) at (0,0)
  {Give $W_a$ to $a$\\and $J+p_a$ to $b$.};
\node[result,minimum width=55mm,align=center] (l) at (8.4,0)
  {Give $J+p_b$ to $a$\\and $W_b$ to $b$.};
\draw[wire] (k.north) to[bend left=25] node[above,tag] {If $a$ X-envies $J+p_a$, remove $s$ from $J$.} (l.north);
\draw[wire] (l.south) to[bend left=25] node[below,tag] {If $b$ X-envies $J+p_b$, remove $s$ from $J$.} (k.south);
\end{tikzpicture}

\smal{In both assignments $d$ keeps $D$. At termination the three owners witness $H$.}
\end{center}
\subsubsection*{Second argument. No two deletions from $D$}
For either $p\in\{p_a,p_b\}$ and any $U\subseteq D$ missing at least
two goods, we have $k(U+p)<t_k$ for both $k=a,b$. Otherwise choose
$U$ of smallest size over both agents and both choices of $p$.
If $k(U+p)\ge t_k$, give $U+p_\ell$ to $k$ and $W_\ell$ to $\ell$.
Agent $k$ still meets $t_k$ since $k(p_\ell)>k(p_k)$ and does not
envy $W_\ell$ by \eqref{sat:11}. If $\ell$ X-envies $U+p_\ell$,
the offending deletion removes a good of $U$ by \eqref{sat:10},
contradicting minimality. This two-owner configuration leaves at
least two spares, which is impossible.

Consequently $\rho_h(D-y+p_k)\le t_h$ for $h=a,b$ and every
$y\in D$. Deleting $p_k$ uses \eqref{sat:10} and every other deletion
uses the second argument. If $d(y)<d(p_k)$, replace $D$ by
$D-y+p_k$ while $k$ keeps $W_k$ and $\ell$ keeps $H$. This improves
on $\lambda$ and leaves $y$ as a spare. Hence
\begin{equation}\label{sat:12}
   \min_{y\in D} d(y)>\max\{d(p_a),d(p_b)\}>\lambda-r ,
   \qquad \rho_d(D)<r.
\end{equation}
This excludes $\lambda=\beta$ by \eqref{sat:5}. Now $k(D)<t_k$ for both agents.

\subsection{Exchanging a spare worth more than the utility gap}\label{costly}
Continue with both thresholds met and $\lambda>\beta$. Choose $k$ so that spare $p_k$ is worth more to $d$ than the gap $\lambda-r$. Let $p=p_k$, $q=p_\ell$, and $F=C\setminus\{p,q\}$. Then $W_k=F+q$ and $W_\ell=F+p$. By \eqref{sat:10}--\eqref{sat:12},
\[
 \rho_d(W_k)\le\lambda-d(p)<r,\qquad
 \rho_d(D-y+p)\le\rho_d(D)<r\quad(y\in D).
\]
For the first bound, add $p$ to a min-good deletion of $W_k$ for
$d$ to get a deletion of $C$. The second uses replacement by a
cheaper good. It also holds for $D-y+q$.

For every $y\in D$, $\ell(D-y+p)<t_\ell$. Otherwise giving
$D-y+p,W_k,S$ to $\ell,k,d$, respectively, witnesses $H$, using
\sect{decrease} for the comparison from $k$. In particular
$\ell(H)\ge\rho_\ell(D+p)$. With $W_k,H,D$ assigned to $k,\ell,d$
respectively and $p$ the spare, \sect{onespare} gives a minimal
desired bundle inside a proper subset of $D+p$. Agent $d$ cannot
desire it since $p$ is cheaper to her than every good of $D$.
Only $k$ can desire it. By the second argument in \sect{decrease}
it omits just one good of $D$. Thus for some $y\in D$,
\[
       R=D-y+p,\qquad k(R)>k(W_k),\qquad k(y)<k(p).
\]
Indeed $k(D-y+p)>k(W_k)\ge t_k>k(D)$ gives the last inequality.
Put $T=W_k+y$. Then $\rho_k(T)=k(W_k)$ since $p$ is least valuable
to $k$ in $C$ and $k(y)<k(p)$.

\subsubsection*{Giving $R$ to $k$, $H$ to $\ell$ and $T$ to $d$}
To check $d$'s comparisons, first give $D-y+q$ to $k$ and $W_\ell$
to $\ell$. This is a two-owner configuration. Agent $k$ prefers $q$
to $p$ and does not envy $W_\ell$ by \eqref{sat:11}. Agent $\ell$
does not X-envy $D-y+q$ by \sect{decrease}. By \eqref{sat:5}
and the deletion bound above, $d$ must prefer $W_\ell$. Hence
\[
 d(T)>d(W_\ell)>d(S),\qquad d(q)<\lambda-d(S)<d(p).
\]
Indeed \eqref{sat:5} gives $\rho_d(W_\ell)>d(S)$, since
$\rho_d(D-y+q)<r$ rules out $D-y+q$ as the preferred holding.
Also $d(y)>d(p)$ and $\lambda\ge\rho_d(C)\ge\rho_d(W_\ell)+d(q)$.
Thus $d$ holding $T$ is X-content with respect to $H,S,R$.
Also $\Di(R)\subseteq\F$. For any deletion of $R$, assign $W_k$
to $k$ and $S$ to $d$. They are mutually EFX and neither X-envies
$H$ or that deletion by \sect{decrease}. Displacement makes the
deletion an offer.

If $\ell$ holding $H$ X-envies $T$, the min-good deletion of $T$
for $\ell$ is $T-q$. Indeed $\ell(T-y)=\ell(W_k)<t_\ell$ and $q$
is least valuable to $\ell$ in $W_k$. Giving $R$ to $k$ and $T-q$
to $\ell$ yields a two-owner configuration with spare $q$, since
$k(R)\ge\rho_k(T)$ and $\ell(R)<t_\ell$. By \eqref{sat:5} agent $d$
prefers $T-q$, since $\rho_d(R)<d(S)$. Apply \eqref{sat:6} with
$V=T-q$ and $Z=R+q$. Agent $d$ does not X-envy $R+q$ since $q$
is least valuable to her there by \eqref{sat:12} and $d(q)<d(p)$.
Agent $\ell$ holding $H$ does not X-envy $R+q$ either, since
$\ell(H)\ge\rho_\ell(D+p)$ and $\ell(q)<\ell(y)$. The latter
follows from $\ell(T-q)>\ell(H)>\ell(W_k)=\ell(T-y)$.
Since $\ell(T-q)>\ell(H)$, she remains X-content with respect
to $R+q$ when holding $T-q$.
Thus both reference values meet the EFX thresholds for $Z$.
By \sect{move}, $\Di(Z)\subseteq\F$, and by \eqref{sat:5},
$\Di(V)\subseteq\F$. This makes \eqref{sat:6} a $K_4$-certificate.

Otherwise this assignment is a complete witness and only the deletion
test for $T$ remains. For a non-offer deletion $N$ of $T$, use
\sect{switch} with $k$ holding $R$. Agent $d$ given $S$ must X-envy
$N$. Thus $N$ for $d$ and $H$ for $\ell$ are distinct reference
bundles preferred to $S,R$ by \eqref{sat:4}. The case of two non-offers
gives a $K_4$-certificate. This excludes the case in which both agents
can meet their thresholds with a deletion of $C$.

\subsection{Only one agent can meet her threshold with a deletion of \texorpdfstring{$C$}{C}}\label{localend}
Return to the partition in \sect{third}. It remains to consider
$\lambda>\beta$ with $\rho_i(C)<t_i$ and $\rho_j(C)\ge t_j$.
Agent $j$ reaches $t_j$ with $W=C-g$ from \sect{onespare} through
\sect{third}. Since $i(H)>\rho_i(C)$, assigning $H,C,D$ to $i,j,d$
respectively gives a complete witness in which $j$ improves from $W$.
All deletions of $H,D$ are offers, so some $N=C-f$ must be a non-offer.

We have $i(N)<t_i$. If $j(N)\ge t_j$, use the case of two non-offers
in \sect{switch} with $d$ holding $D$ and reference bundles $H$ for $i$
and $N$ for $j$, using \eqref{sat:4}. This gives a $K_4$-certificate.
Hence $j(N)<t_j$ as well. Displacement with $H,N,S+f$ gives
$d(D)<\rho_d(S+f)$, so
\[
                \rho_d(N)\le\lambda-d(f)<\rho_d(S).
\]
Now use $N$ as the non-offer, with $i,j$ as alternative owners
of $H$ and $d$ holding $D$. Both can take $H$ by \eqref{sat:4},
since $k(H)>t_k>\max\{k(N),k(S)\}$ for $k=i,j$. We use only the
common-reference bounds, which impose no hypothesis on deletions
of $N$. Thus \sect{sharedold} through \sect{switch} give
\begin{equation}\label{sat:13}
         k(D)<t_k,\qquad \rho_k(D+f)\le t_k\qquad (k=i,j).
\end{equation}
Indeed $\max\{\rho_k(N),\rho_k(H)\}=t_k$ and $d(S)>\rho_d(N)$.

\subsubsection*{Lowering the threshold once more}
Apply Lemma~\ref{lem:other} to the non-offer $N$ with $i,j$ as
alternative owners of $H$ and $d$ holding $D$. Its hypothesis holds because
$\rho_i(H)=t_i>i(N)\ge\rho_i(N)$. In particular $j(S)<\rho_j(N)$.

Let $K=C-q$ be the min-good deletion of $C$ for $j$. We have
$j(K)\ge j(W)\ge t_j$, so $q\ne f$. Since $q$ is also least valuable
in $N$ to $j$, we have $j(S+q)<j(N)<t_j$. Assign $K$ to $j$ and $D$
to $d$. Displacement with $H,S+q$ forces $d(q)>\lambda-\rho_d(S)$.

By \eqref{sat:13}, $j(K)\ge\rho_j(D+q)$ since $j(q)<j(f)$.
For every $y\in D$, $i(H)\ge\rho_i(D-y+q)$. Otherwise assigning
an offending deletion to $i$ and $K$ to $j$ would leave two spares
in a two-owner configuration. Thus $d(y)>d(q)$ for every $y$, since
otherwise replacing $D$ by $D-y+q$ improves on $\lambda$.

Adding $q$ to a min-good deletion of $K$ for $d$ gives
$\rho_d(K)\le\lambda-d(q)<\rho_d(S)$. Also
$\rho_d(D-y+q)\le\rho_d(D)<\rho_d(S)$ by the strict bound on $d(q)$.
Thus $d$ given $S$ is X-content with respect to $K$ and every
$D-y+q$. If $i(D-y+q)\ge t_i$, giving $D-y+q,K,S$ to $i,j,d$
respectively witnesses $H$. Consequently $i(D-y+q)<t_i$ for all $y$.
Together with $i(D)<t_i$, $j(K)\ge\rho_j(D+q)$ and $d(y)>d(q)$, this
means that no proper subset of $D+q$ is desired in the three-owner
configuration maximizing $d(D)$ in which $i,j,d$ hold $H,K,D$, respectively.
This contradicts \sect{onespare} and proves Proposition~\ref{prop:local}.\finish

\subsection{Proof of the three-agent threshold lemma for all orderings}\label{satproof}
Return to Lemma~\ref{sat}, with the minimal non-offer denoted by $H$.
Let $b,d$ hold $B,D$ respectively, as in that lemma, and let $a$
be the remaining offering agent. The two owners are mutually EFX,
neither X-envies $H$, both prefer their holdings to $S$, and a
spare remains.

\lab{The omitted agent.}
Every such pair forces $a(S)<t_a$. Indeed if $a(S)>t_a$, the
argument in \sect{pair} with $a$ in the omitted role forces
$b(S)<t_b$ and $d(S)<t_d$. We then have the two-owner configuration
excluded by Proposition~\ref{prop:local} after relabeling.
Equality is impossible since $S$ is nonempty and disjoint from $H$.

Suppose one of the two owners, say $d$, has $d(S)>t_d$. We rule out both possibilities for $b(S)$. This will prove the lemma.

\subsubsection*{Only one agent above threshold}
If $b(S)<t_b$, Proposition~\ref{prop:local} applies. If $a$ given
$H$ is X-content with respect to $B,D$, then $(H,B,D)$ is a
three-owner configuration in order $(a,b,d)$. Otherwise $a$ prefers
at least one of $B,D$ to $H$. If she prefers $D$ to $B$, giving $D$
to $a$ while $b$ keeps $B$ yields a pair as above omitting $d$,
which is impossible since $d(S)>t_d$.

Thus $a$ prefers $B$. Agents $a,b$ are alternative owners of $B$
with $d$ holding $D$ as in \sect{sharedold}. There is just one spare
$x$. Either agent given $H$ must X-envy $B$, since otherwise the
common-reference case of \sect{switch} gives a $K_4$-certificate.
For $k=a,b$ a min-good deletion $L_k$ of $B$ for $k$ therefore
satisfies $k(L_k)>k(H)$ and $k(L_k)\ge\rho_k(D+x)$ by that same
case.

Apply Lemma~\ref{lem:other} to the alternative owners of $B$ with
$d$ holding $D$, once in each order. Since $k(L_k)>k(H)>t_k$,
this gives $\ell(L_k),\ell(D)<t_\ell$ for both orders $k,\ell$.
If $\ell$ given $H$ X-envies $D+x$, giving an offending deletion
to $\ell$ and $L_k$ to $k$ yields a two-owner configuration with two
spares as in \sect{both}. Otherwise assigning $H,L_b,D+x$ to $a,b,d$
respectively yields a three-owner configuration. Both alternatives
are impossible.

\subsubsection*{Two owners above threshold}
Here $b(S)>t_b$ and $d(S)>t_d$. We argue directly by improving the sum of two utilities while retaining a spare.
The omitted-agent argument forces $a$ to prefer $H$ to $B,D$,
since otherwise she could take her preferred rival bundle alongside
the remaining owner. Among mutually EFX assignments giving $H,B,D$
to $a,b,d$ respectively, with $b,d$ preferring their holdings to
$S$ and a spare outside $HSBD$, maximize $b(B)+d(D)$. The same
preference of $a$ holds throughout.

Fix a spare $g$. Each of $B+g,D+g$ must contain a proper subset
desired at the current utilities. Otherwise add $g$ to that side,
say $B$. A further spare contradicts maximality. With no spare the
assignment gives a complete witness, and $\Di(D)\subseteq\F$ by the
two-spare argument in \sect{onespare}. Hence $B+g$ has a non-offer
deletion $N$. Now \sect{switch} with $d$ holding $D$ forces $b$
given $S$ to X-envy $N$. Taking $N$ as the reference bundle for $b$
and $H$ for $a$ gives a $K_4$-certificate by the case of two non-offers.

Take a minimal desired bundle strictly inside each enlargement.
Maximality rules out the original owner desiring the bundle on her
own side. Agent $a$ cannot desire it either, since giving it to
$a$ alongside the unchanged opposite holding would omit an agent
above threshold. Thus $d$ desires the bundle on the $B$ side and
$b$ the one on the $D$ side. Neither envies the other's original
holding, since otherwise taking that holding and giving the other
agent her desired bundle improves both. The two desired bundles
therefore contain $g$. Write $D=PT$ and $B=QL$ so the bundles are
$P+g$ for $b$ and $Q+g$ for $d$. Both $L,T$ are nonempty.
Since neither owner desires the bundle on her own side,
\[
        b(L)>b(g)>b(T),\qquad d(T)>d(g)>d(L).
\]
If $a(L)<a(T)$, give $PL$ to $b$ and $Q+g$ to $d$. The first bundle improves on $P+g$ for $b$ and is cheaper than $D$ for $a,d$. Minimality guarantees EFX toward the second bundle. If $a(T)<a(L)$ give $P+g$ to $b$ and $QT$ to $d$. This time $QT$ improves on $Q+g$ for $d$ and is cheaper than $B$ for $a,b$. In both cases $a$ keeps $H$, both owners improve and a nonempty set remains unassigned, contradicting maximality.

This excludes all cases in which one of the owners is above threshold and proves Lemma~\ref{sat}. \finish

\section{Reproducing the ten-good verification}\label{app:replay}
\subsection{Reading one entry of the finite proof}
Number the goods from $0$ through $9$ and encode a bundle $A$ as $\sum_{k\in A}2^k$. The field \texttt{profiles} lists the witness configurations. Each entry stores the four agents in order $e,n,t,c$ followed by the masks of $U,L,V,H,T,S,g,W$. For example the first configuration in the supplied list has
\[
 \begin{array}{c|cccccccc}
       &U&L&V&H&T&S&g&W\\ \hline
 \text{mask}&3&4&8&48&64&384&512&17\\
 \text{goods}&\{0,1\}&\{2\}&\{3\}&\{4,5\}&\{6\}&\{7,8\}&\{9\}&\{0,4\}.
 \end{array}
\]
The first candidate reassignment on that line is of type 1. The masks of the new
triangle holdings are $(17,546,64)$. Thus the reassignment is
\[
  (\,\{0,1,2\},\,\{3,4,5\},\,\{6\}\,)
     \quad\longrightarrow\quad
  (\,\{0,4\},\,\{1,5,9\},\,\{6\}\,).
\]
It leaves the favorite offer untouched. Agent $e$ improves because the first new holding is $W$ and $e(W)>e(T)>e(E)$. Agent $t$ keeps $T$. If $n$ also improved and the three agents remained mutually EFX, the old triangle would fail Pareto maximality. Thus at least one of the following must occur.
\begin{itemize}\tightlist
\item $n(\{3,4,5\})>n(\{1,5,9\})$.
\item Some owner X-envies another owner's new bundle.
\end{itemize}
For example, the second alternative includes $e(\{1,9\})>e(\{0,4\})$. The validator takes the disjunction of all the reasons, including any redundant ones. One candidate reassignment alone need not rule out a case. For a counterexample, all listed reassignments must fail at the \emph{same} valuation matrix. For a pair of configurations, the stored configuration index specifies the roles in which to read the proposed reassignment.

The order of lines in the file is immaterial. The check for a two-good $T$ does not use the fixed-singleton constraints. A script may test those four lines at the end without reversing the logical order of the proof.

\par\noindent\begin{minipage}{\linewidth}
\subsection{Reproduction}
Extract \texttt{K4\_EFX\_ten\_goods\_verification.zip} and open the
\texttt{K4\_EFX\_ten\_goods} directory. Use Python 3.12 and a C++17
compiler. Keep assertions enabled.
\begin{verbatim}
python -m pip install -r requirements.txt
g++ -O3 -std=c++17 profiles.cpp -o profiles
python roles.py
python symmetry.py
python verify.py
python crosscheck.py
\end{verbatim}
\end{minipage}\par
The requirements pin \texttt{z3-solver} to 5.5.0.0 and \texttt{cvc5}
to 1.5.0. On platforms supporting \texttt{fork}, the first checker
also accepts a worker count. The second checker accepts a worker
count on Windows as well.
The first two Python checks test the role choices and the permutation reduction. The third runs the linear elimination step in C++, compares the resulting inventory with the data, checks disjointness, completeness where required and the other type restrictions, then calls Z3. The last script repeats the arithmetic checks in cvc5. It relies on the third for validation of the data. An error, timeout or unknown answer cannot certify a case.

The checks gave 8,064 abstract role patterns. For each fixed target, the relabelings of the representatives recover all $9!/3!=60{,}480$ orders. There are $32{,}760$ representatives for a target within the first favorite offer and $12{,}840$ otherwise. Thus, counting both shapes of each configuration, both orders of the second pair of endpoints and the allowed second choosers, the total is
\[
  8\big((6\cdot12{,}840+32{,}760)+12{,}840+2\cdot12{,}840\big)
     =1{,}186{,}560.
\]
In the linear elimination step, each rejection of a strict linear system is checked against the original inequalities by \texttt{LP::verify}. For a claimed implication $i(A)\ge i(B)$ it tests infeasibility after adding $i(B)>i(A)$, unless inclusion suffices. For a capped comparison it adds both strict inequalities expressing a drop below the utility floor. The programs use the same ten goods and four valuations for both members of each pair.

As a separate check of the enumeration, a C\# implementation of the
linear elimination step with checked integer arithmetic reproduced all three elimination
counts and the same $814$ surviving pairs, including their multiplicities.

Both arithmetic checkers returned unsatisfiable in every case.
The archive includes their logs, \texttt{replay.log} and \texttt{crosscheck.log}.
The two solvers share the same candidate reassignments. Their agreement checks the arithmetic
encodings and does not independently establish the hand reductions.

\end{document}